\documentclass[twocolumn,resetfootnote]{aastex701}
\usepackage{amsmath}
\usepackage{bm}
\usepackage{graphicx}
\usepackage{enumitem}
\graphicspath{{figure/}}
\newsavebox{\papermathbox}
\newcommand{\papermath}[1]{%
\sbox{\papermathbox}{$\displaystyle #1$}%
\ifdim\wd\papermathbox>\dimexpr\linewidth-22pt\relax
\resizebox{\dimexpr\linewidth-22pt\relax}{!}{\usebox{\papermathbox}}%
\else\usebox{\papermathbox}\fi}
\begin{document}
\title{Producing Repeating Partial TDEs and Stellar EMRIs in Nuclear Star Clusters: Long-Term Orbital Evolution with Two-body Relaxation and Dynamical Tides} 
\author[orcid=0009-0002-1484-9278]{Tu Guo}
\affiliation{Tsung-Dao Lee Institute, Shanghai Jiao Tong University, Shanghai 201210, People's Republic of China}
\affiliation{School of Physics and Astronomy, Shanghai Jiao Tong University, Shanghai 200240, People's Republic of China}
\email[show]{tu.guo\_TDLI@sjtu.edu.cn}

\author[orcid=0000-0002-1934-6250]{Dong Lai}
\affiliation{Tsung-Dao Lee Institute, Shanghai Jiao Tong University, Shanghai 201210, People's Republic of China}
\affiliation{School of Physics and Astronomy, Shanghai Jiao Tong University, Shanghai 200240, People's Republic of China}
\affiliation{Center for Astrophysics and Planetary Science, Department of Astronomy, Cornell University, Ithaca, NY 14853, USA}
\email[show]{donglai@sjtu.edu.cn}
\begin{abstract}

A star passing within the tidal radius ($r_t$) of a supermassive black hole (SMBH) can be fully disrupted, producing an electromagnetic flare known as a tidal disruption event (TDE). On a bound orbit with a pericenter distance $r_p\simeq 2r_t$, it may instead survive and produce repeating partial tidal disruption events (rpTDEs) at intervals set by its orbital period. Prior to rpTDEs, the star may experience substantial tidal interaction with the SMBH; how tides influences the rate and observed property of rpTDEs is unclear. We develop an algebraic map to study the long-term evolution of a star on a highly eccentric orbit in a nuclear star cluster, taking into account the effects of two-body relaxation and dynamical tides. Assuming that tidal dissipation leaves the stellar structure unchanged, we find that stars on orbits with initial periods longer than a few hundred years evolve to experience rpTDEs (for SMBH mass of $\sim 10^6 M_\odot$), whereas those with periods shorter than a few tens of years predominantly become stellar extreme mass ratio inspirals (EMRIs), with only a small fraction becoming rpTDEs. In a minimal (but approximate) extension of the model that allows stellar expansion from accumulated tidal heating, systems initially destined to become EMRIs instead reach rpTDEs through mass loss or mass transfer around the pericenter. Our results suggest that stars associated with short-period rpTDEs have experienced significant long-term tidal heating prior to the rpTDE phase, and thus may have structures quite different from those of normal main-sequence stars.

\end{abstract}

\section{Introduction}\label{sec:1}

The tidal field of a supermassive black hole (SMBH) can overcome the self-gravity of a nearby star and disrupt it \citep{ELCHills1975_1,ELCRees1988_2}. The characteristic distance is the tidal radius,
\begin{equation}
\papermath{r_t=\left(\frac{M}{m}\right)^{1/3}R,}
\label{eq:source-11}
\end{equation}
where $M$ is the SMBH mass, and $m$ and $R$ are the stellar mass and radius. Full disruption may occur at a pericenter distance $r_p\lesssim r_t$; the precise disruption condition depends on stellar structure. For a nearly parabolic encounter, approximately half of the debris remains bound and returns to feed an accretion flow \citep{ELCRees1988_2,ELCBonnerotStone2021_6}, resulting in a tidal disruption event (TDE) that can be observed at multiple wavebands from radio to X-ray\citep{ELCKDAlexander2020_65,ELCGezari2021_3}. These events reveal otherwise quiescent SMBHs at the centers of nuclear star clusters (NSCs) \citep{ELCStoneMetzger2016_66}, and provide useful probes of SMBH properties and of the nuclear stellar environments \citep{ELCStone2020_4,ELCRossi2021_5}.

At $r_p\sim 2r_t$, the low-density stellar envelope can be stripped while the dense core may survive \citep{ELCGuillochonRamirezRuiz2013_16,ELCGuillochonRamirezRuiz2015Erratum,ELCRyu2020_17,ELCRossi2021_5}.  Such a star, if bound to the SMBH, may produce repeating partial tidal disruption events (rpTDEs) at intervals set by its orbital period.  Candidate rpTDEs include ASASSN-14ko \citep{ELCPayne2021_7}, AT2018fyk \citep{ELCWevers2023_8,ELCPasham2024_9}, eRASSt J045650.3\ensuremath{-}203750 \citep{ELCZLiu2023_10,ELCZLiu2024_11}, AT2020vdq \citep{ELCSomalwar2025_12}, and AT2022dbl \citep{ELCLin2024_13}, with recurrence intervals ranging from months to a few years. There are also a number of repeating nuclear transients, although the observed irregular recurrence intervals caution against identifying all of them as rpTDEs \citep{ELCZLiu2023_10,ELCZLiu2024_11,ELCHinkle2026_14}.

A number of hydrodynamical simulations have been carried out to study partial TDEs. The mass loss, debris fallback, and flare luminosity depend on the stellar structure and spin and on the pericenter distance \citep{ELCGuillochonRamirezRuiz2013_16,ELCMacLeod2013_23,ELCGuillochonRamirezRuiz2015Erratum,ELCRyu2020_17,ELCCLiu2023_18,ELCBandopadhyay2024_20,ELCBandopadhyaySpin2026}. Repeated mass loss can stabilize the star in some cases \citep{ELCBandopadhyay2024_20,ELCBandopadhyayCoughlinNixon2025_21}. In other cases, the star expands, becomes less dense, and undergoes runaway mass loss followed by complete disruption \citep{ELCCLiuYarzaRamirezRuiz2025_19}. These studies connect the prescribed initial conditions (the stellar orbit and structure) to partial TDE flares, but leave open how the star acquires its orbit and what dynamical and thermal evolution precedes the first partial disruption.

Two-body relaxation in an NSC is believed to supply stars to the SMBH TDE loss cone \citep{ELCFrankRees1976_24,ELCLightmanShapiro1977_25,ELCMagorrianTremaine1999_29}. In the empty loss-cone (ELC) regime, angular momentum gradually diffuses on highly eccentric orbits while orbital energy remains nearly constant, allowing the star to approach the partial-disruption boundary \citep{ELCRyu2020_17,ELCBroggi2024_34}. However, periods of months to a few years, as observed in rpTDE candidates, correspond to a narrow semimajor-axis interval within the NSC, with the inner boundary set by the gravitational-wave-dominated region of extreme mass ratio inspirals (EMRIs) \citep{ELCHopmanAlexander2005_32,ELCSariFragione2019_33,ELCRomLinialKaurSari2024_68}. The small supply of short-period rpTDEs through this channel leads to a potential rpTDE formation crisis \citep{ELCSomalwar2025_12,ELCYujunYao2026_15,ELCPanLai2026_35}.

One missing point is that, the classical loss-cone scenario generally neglects tidal effects during repeated pericenter passages.  Dynamical tides exchange energy between the orbit and stellar oscillations and may shorten the orbital period\linebreak[1] \citep{ELCMardling1995Chaos,ELCLiLoeb2013_45,ELCVickLai2018_40,ELCLauMcKeeverYu2026_48}. Can they bring stars from larger semimajor axes into observable short-period rpTDEs? Can the orbital shrinkage due to tides significantly increase the short-period rpTDE formation rate?  To answer these questions, we should couple the angular-momentum changes due to scattering, which occurs mainly around apocenter, to the tidal energy exchange, which occurs at pericenter. Tidal energy dissipation during orbital decay may also alter the \allowbreak\space stellar structure\linebreak[1] \citep{ELCPodsiadlowski1996,ELCAlexanderMorris2003_46,ELCLiLoeb2013_45,ELCPZYaoQuataert2026_47}. In principle, the star's orbital and thermal histories must therefore be considered together.

An alternative channel for producing rpTDEs is the Hills mechanism, in which a binary approaching the SMBH is tidally separated, ejecting one binary component at high velocity and capturing the other onto a bound orbit \citep{ELCHills1988_54,ELCCufariCoughlinNixon2022_55,ELCCufariNixonCoughlin2023_56}. The subsequent evolution of the bound star depends on gravitational scattering and tidal effects \citep{ELCPZYaoQuataert2026_47,ELCPanLai2026_35}. The dynamical evolution model developed here therefore also applies to a star following Hills breakup and capture.

In this paper, we study the long-term evolution of a star on a highly eccentric orbit under gravitational scattering and dynamical tides. Since brute-force N-body integrations and hydrodynamical simulations for such system are not feasible, we construct an orbit-by-orbit algebraic map that captures the key dynamics, and we use Monte Carlo ensembles to analyze the outcomes and determine the rpTDE formation rate. We first hold the stellar structure fixed to isolate the orbital dynamics, then introduce a minimal prescription for tidal heating and stellar expansion. This extension tests whether stellar expansion can cause short-period systems to undergo partial disruption through mass loss near pericenter.

This paper is organized as follows. Section~\ref{sec:2} develops the map and illustrates representative evolutionary trajectories of stellar orbits. Section~\ref{sec:3} presents the Monte Carlo setup, ensemble statistics, a theory of stellar orbital shrinkage, and formation-rate calculation. Section~\ref{sec:4} examines the effects of stellar expansion due to tidal heating. Section~\ref{sec:5} discusses the limitations of our calculations, and Section~\ref{sec:6} summarizes our key findings.

\section{Dynamical Model}\label{sec:2}

We consider an SMBH of mass $M=10^6M_{\odot}$ at the center of a nuclear star cluster composed of identical solar-type main-sequence stars with mass $m=M_{\odot}$ and radius $R=R_{\odot}$, so the mass ratio is $q\equiv m/M=10^{-6}$. Within this cluster, we follow one star on a highly eccentric bound orbit near the TDE loss-cone boundary, tracking how gravitational scattering by the cluster stars and tidal excitation of stellar oscillations jointly change its orbit before stellar disruption.

To describe the long-term evolution of this star, direct $N$-body integration and hydrodynamical simulations over the many orbital periods involved are impractical. However, the dominant perturbations on the stellar orbit are concentrated at different orbital phases: tidal excitation occurs near pericenter, whereas scattering by background stars occurs predominantly near apocenter. Since the orbit changes only gradually in the empty loss-cone regime, we approximate the motion between pericenter and apocenter as Keplerian and apply the perturbations as discrete updates.  In Sections 2 and 3, the stellar structure is held fixed to isolate the orbital dynamics. Tidal heating and stellar expansion are considered separately in Section 4.

For a quick reference, Table~\ref{table:1} summarizes the key quantities and notations used in this paper.

\begin{table}[htb]
\centering
\caption{Summary of the key quantities and notations.}\label{table:1}
\footnotesize
\setlength{\tabcolsep}{3pt}
\begin{tabular*}{\columnwidth}{@{\extracolsep{\fill}}ll@{}}
\hline\hline
Symbol & Meaning \\
\hline
$M$, $m$, $R$ & SMBH mass, stellar mass and radius \\
$r_t$, $r_p$, $\eta$ & Tidal radius, pericenter distance, $r_p/r_t$ \\
$a$, $P$ & Semimajor axis, orbital period \\
$E_B$, $J$ & Orbital energy, specific angular momentum \\
Subscripts $0$, $f$ & Initial and final values \\
$r_h$ & SMBH radius of influence [Eq.~\eqref{eq:source-47}] \\
$t_J$ & Angular momentum relaxation time [Eq.~\eqref{eq:source-53}] \\
$t_\mathrm{GW}$ & GW orbital decay time [Eq.~\eqref{eq:gw-decay-timescale}] \\
$R_J\equiv t_J/P$ & Number of orbits in $t_J$ [Eq.~\eqref{eq:source-67}] \\
$a_\mathrm{GW}$ & Semimajor axis at $t_\mathrm{GW}=t_J$ \\
$a_\mathrm{full}$ & Semimajor axis at $t_J=P$ for $r_p=2r_t$ \\
$c_\alpha$, $\tilde E_\alpha=|c_\alpha|^2$ & Mode amplitude, energy in units of $|E_{B,0}|$ \\
$E_{\alpha,\mathrm{max}}$, $E_{\alpha,\mathrm{resid}}$ & Damping threshold and residual mode energy \\
\hline
\end{tabular*}
\end{table}

\subsection{ Gravitational Scattering}\label{sec:2.1}

In an NSC, two-body gravitational encounters between stars produce order-unity changes in a star's orbital energy on the two-body relaxation timescale \citep{ELCBinneyTremaine2008_B1},
\begin{equation}
\papermath{t_E=\frac{0.339}{\ln \Lambda} \frac{\sigma^3(r)}{G^2m^2 n(r)},}
\label{eq:source-41}
\end{equation}
where $\sigma(r)$ and $n(r)$ are the local stellar velocity dispersion and number density at distance $r$ from the SMBH, respectively. In the SMBH-dominated potential, we have $\sigma(r)\simeq\sqrt{GM/r}$. We adopt the Coulomb logarithm $\ln\Lambda\simeq10$ and assume that the NSC inside the SMBH's radius of influence ($r_h$) is in a steady state described by the Bahcall--Wolf density profile $n(r)\propto r^{-7/4}$ \citep{ELCBahcallWolf1976_27}, with an approximate outer boundary at $r_h$. We normalize the enclosed stellar number to $N_\star(<r_h)=M/m$, which gives
\begin{equation}
\papermath{n(r)=\frac{5M}{16\pi m r_h^3}\left(\frac{r}{r_h}\right)^{-7/4}.}
\label{eq:nsc-density}
\end{equation}
Using the $M-\sigma$ relation $M$$\simeq$$10^8M_\odot$$[\sigma(r_h)/200\mathrm{~km~s}^{-1}]^4$ \citep{ELCTremaine2002_28}, we find
\begin{equation}
\papermath{r_h\equiv \frac{GM}{\sigma(r_h)^2}\simeq M_6^{1/2}~\mathrm{pc},}
\label{eq:source-47}
\end{equation}
where $M_6\equiv M/(10^6M_\odot)$.

A star in an NSC is perturbed by many weak gravitational encounters and may enter a highly eccentric orbit and approach the TDE loss-cone boundary. On a highly eccentric orbit, the timescale for an order-unity fractional change in the star's specific orbital angular momentum $J$ is \citep{ELCLightmanShapiro1977_25,ELCMerritt2013_30,ELCSariFragione2019_33}:
\begin{equation}
\papermath{t_J\simeq (1-e^2)t_E,}
\label{eq:source-53}
\end{equation}
where $e$ is the orbital eccentricity.

Although $t_E$ is typically much longer than the orbital period, $t_J$ can be much shorter and comparable to the orbital period for highly eccentric orbits. The ratio of $t_J$ to the orbital period $P$ is
\begin{equation}
\papermath{R_J(P,\eta)\equiv \frac{t_J}{P}\simeq 2\times 10^5 ~\eta~ \left( \frac{P}{10~\mathrm{yr}} \right)^{-3/2}},
\label{eq:source-67}
\end{equation}
where $\eta\equiv r_p/r_t$ is the pericenter distance in units of the tidal radius, and the numerical factor uses the adopted SMBH and cluster parameters. 

In the full loss-cone regime, we have $R_J\lesssim1$, and the angular momentum (and hence $r_p$) can change by order unity in one orbit, allowing a star to reach the $r_p\lesssim r_t$ limit within a few orbits and be tidally disrupted. By contrast, scattering in the empty loss-cone regime, where $R_J\gg1$, produces only a small fractional change in $r_p$ per orbit, so the star can complete many pericenter passages as its pericenter diffuses toward the rpTDE boundary at $r_p\simeq2r_t$. Note that for the adopted SMBH and stellar parameters, the transition $R_J\simeq1$ at the rpTDE boundary ($\eta=2$) occurs at a semimajor axis (denoted as $a_\mathrm{full}$) slightly smaller than $r_h$. Both full and empty loss cones therefore contribute TDEs in this SMBH--NSC model \citep{ELCFrankRees1976_24,ELCLightmanShapiro1977_25,ELCCohnKulsrud1978_26,ELCSariFragione2019_33}.

We now translate this relaxation dynamics into an orbit-by-orbit update in the empty loss-cone regime ($R_J\gg1$). For a star with specific angular momentum $J=\sqrt{GMa(1-e^2)}\simeq\sqrt{2GMr_p}$, a mean-square angular-momentum change of order $J^2$ accumulates over $t_J$, or $t_J/P$ orbits, so the characteristic change per orbit is
\begin{equation}
\papermath{|\Delta\boldsymbol J|\sim\frac{J}{\sqrt{R_J}}.}
\label{eq:diffusion-step-variance}
\end{equation}
We apply this change near each apocenter passage at fixed orbital energy. Since the position vector there is nearly parallel to the apsidal line, the scattering-induced $\Delta\boldsymbol J$ lies in the plane perpendicular to the eccentricity vector. We therefore represent angular-momentum diffusion by a two-dimensional random walk \citep[see also][]{ELCHuangLu2026_59}.

Let $\boldsymbol J_k$ be the specific orbital angular momentum just before the $k$th apocenter passage (see Figure \ref{fig:1}). With period $P_k$ and (dimensionless) pericenter distance $\eta_k$ evaluated on the orbit entering that passage, the orbital update around the apocenter is
\begin{equation}\label{eq:source-189'}
\boldsymbol J_{k+1}=\boldsymbol J_k+\Delta\boldsymbol J_k,
\end{equation}
where
\begin{equation}
\begin{aligned}
\Delta\boldsymbol J_k&=\frac{\sigma_{J,k}}{\sqrt{2}}\boldsymbol\xi_k,\\
\sigma_{J,k}^2&\equiv\langle|\Delta\boldsymbol J_k|^2\rangle
=\frac{J_k^2}{R_J(P_k,\eta_k)}.
\end{aligned}
\label{eq:source-189}
\end{equation}
Here $\boldsymbol\xi_k$ is a two-dimensional vector in the plane perpendicular to the eccentricity vector, of which the components are independent standard Gaussian variables (with mean equal to zero and variance equal to one, i.e., $\xi_{x,y}\sim \mathcal N (0,1)$). Each component of $\Delta\boldsymbol J_k$ has variance $\sigma_{J,k}^2/2$. At high eccentricity, $r_p\simeq J^2/(2GM)$, so the update sets the next pericenter through $r_{p,k+1}=r_{p,k}(J_{k+1}/J_k)^2$. 

\subsection{Dynamical Tides}\label{sec:2.2}

As the star passes through pericenter, the rapidly varying tidal field of the SMBH excites oscillation modes in the star, a process known as dynamical tides \citep{ELCPressTeukolsky1977_36,ELCLai1997_37}. For sufficiently small pericenter distances and large eccentricities, repeated passages can drive chaotic growth of the mode amplitude, eventually leading to nonlinear dissipation \citep{ELCMardling1995Chaos,ELCVickLai2018_40,ELCWu2018_41,ELCVickLaiAnderson2019_42}. We model these encounters following \citet{ELCVickLai2018_40} and \citet{ELCVickLaiAnderson2019_42}.

\begin{figure*}[tp]
\centering
\includegraphics[width=0.8\textwidth]{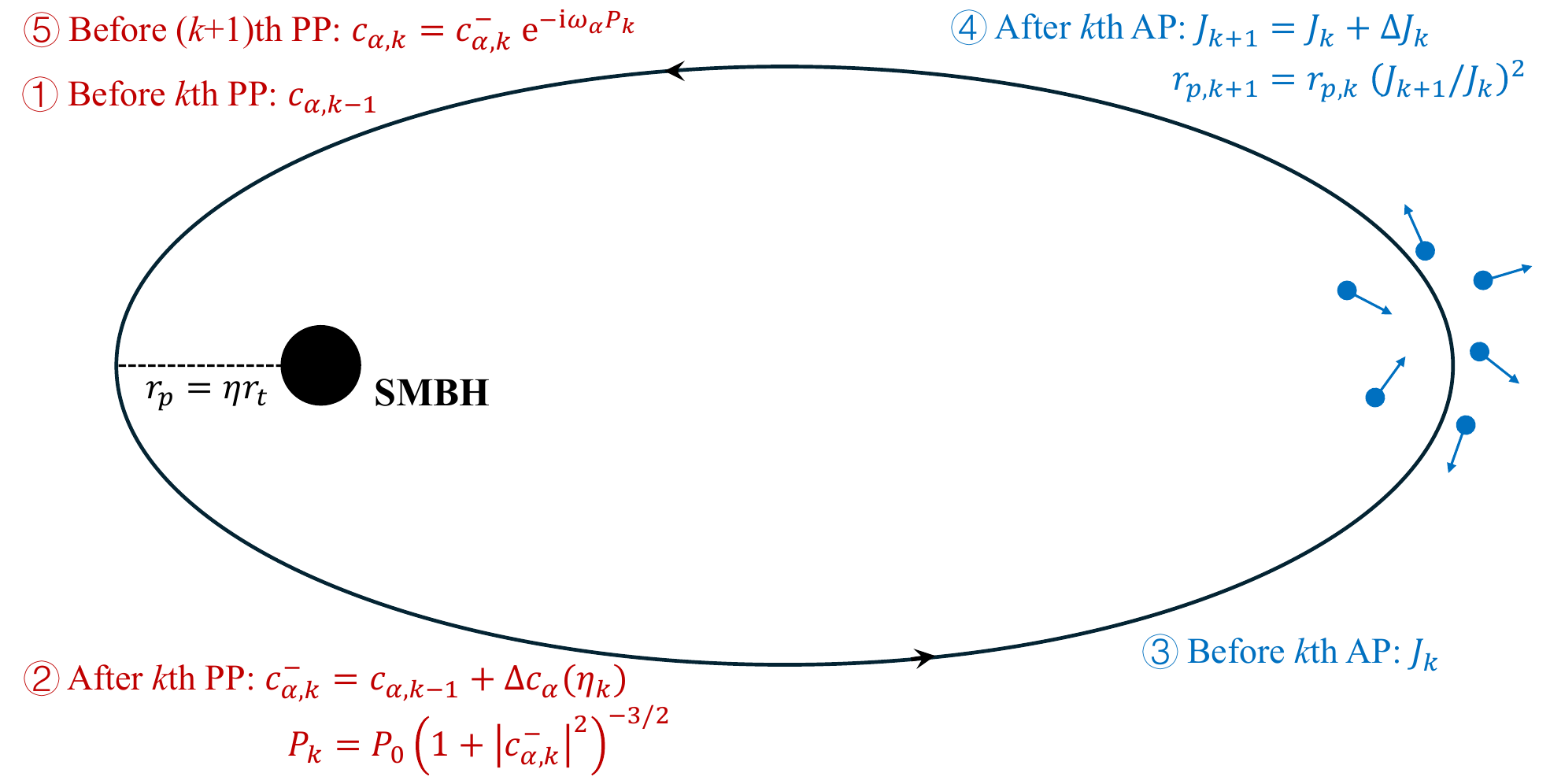}
\caption{A schematic diagram illustraing the algebraic map for the dynamical evolution of a star on a highly eccentric orbit around a SMBH in NSC. For simplicity, we consider a single oscillation mode $\alpha$ in the star, with mode frequency $\omega_\alpha$ and complex amplitude $c_\alpha$ (normalized so that the dimensionless mode energy $\tilde E_\alpha=E_\alpha/(GMm/2a_0)=|c_\alpha|^2$). Just before the $k$th pericenter passage (PP), the amplitude is $c_{\alpha, k-1}$. Just after the passage it is $c_{\alpha, k}^-=c_{\alpha, k-1}+\Delta c_\alpha(\eta_k)$ (where $\eta_k\equiv r_{p,k}/r_t$ depends on the angular momentum $J_k$), and the orbital period becomes $P_k=P_0(1+|c_{\alpha, k}^-|^2)^{-3/2}$, where $P_0$ is the initial period. Around the following apocenter passage (AP), scattering with background stars changes the orbital angular momentum from $\boldsymbol J_k$ to $\boldsymbol J_{k+1}=\boldsymbol J_k+\Delta\boldsymbol J_k$, with $\Delta\boldsymbol J_k$ given by Eqs.~\eqref{eq:source-189'} and \eqref{eq:source-189}. The mode amplitude just before the $(k+1)$th pericenter passage is $c_{\alpha, k}=c_{\alpha, k}^-\mathrm e^{-\mathrm i \omega_\alpha P_k}$.}\label{fig:1}
\end{figure*}

Consider a star with initial semimajor axis $a_0$, pericenter $r_{p,0}=\eta_0r_t$, and no initial oscillations. At the $k$th pericenter passage, the pericenter distance $r_{p,k}=\eta_k r_t$ is set by the specific angular momentum $\boldsymbol J_k$ produced by the preceding scattering step (see Figure \ref{fig:1}). Let $c_{\alpha,k-1}$ be the complex amplitude of mode $\alpha$ just before this passage. The amplitude immediately afterward is
\begin{equation}
\papermath{c^-_{\alpha,k}=c_{\alpha,k-1}+\Delta c_\alpha(\eta_k).}
\label{eq:source-210}
\end{equation}
We normalize the amplitude so that the mode energy $E_\alpha$ in units of the initial orbital binding energy is
\begin{equation}
\papermath{\tilde E_\alpha\equiv\frac{E_\alpha}{|E_{B,0}|}
=|c_\alpha|^2,~\text{with } |E_{B,0}|=\frac{GMm}{2a_0}.}
\label{eq:mode-normalization}
\end{equation}
The quantity $\Delta c_\alpha(\eta_k)$ depends on the stellar structure, the mode index $\alpha$, and the pericenter distance $\eta_k$. Appendix~\ref{sec:appendix-kick} gives the equations used to calculate $\Delta c_\alpha(\eta_k)$.

After the $k$th pericenter passage the orbital period becomes
\begin{equation}
\papermath{P_k=P_0\left(1+\sum_\alpha|c^-_{\alpha,k}|^2\right)^{-3/2},}
\label{eq:map-kepler-update}
\end{equation}
where $P_0=2\pi(a_0^3/GM)^{1/2}$ is the initial orbital period. 

As the star continues toward the apocenter, $P_k$ remains fixed while the scattering step in Eqs.~\eqref{eq:source-189'} and \eqref{eq:source-189} changes $\boldsymbol J_k$ to $\boldsymbol J_{k+1}$ and sets $\eta_{k+1}$. Neglecting mode damping, the amplitude just before the next pericenter passage is
\begin{equation}
\papermath{c_{\alpha, k}=[c_{\alpha, k-1}+\Delta c_\alpha(\eta_k)]\exp(-\mathrm i\omega_\alpha P_k).}
\label{eq:map-phase-advance}
\end{equation}
The map then continues with $r_{p,k+1}=\eta_{k+1}r_t$. Figure~\ref{fig:1} shows the two updates along an orbit.

In the remainder of this paper, we shall consider solar-type stars and include only the f-mode, which dominates tidal energy transfer. For a star with no initial oscillation, the first tidal kick shifts the phase at the next encounter by
\begin{equation}
\papermath{\omega_\alpha|\Delta P_1|=\omega_\alpha|P_1-P_0|
\simeq\frac32\omega_\alpha P_0|\Delta c_{\alpha}(\eta_0)|^2.}
\label{eq:source-125}
\end{equation}
Recent works show that when $\omega_\alpha|\Delta P_1|\gtrsim 1$, the mode amplitude can experience chaotic, quasi-diffusive growth (\citealp{ELCVickLai2018_40,ELCWu2018_41}; see also \citealp{ELCMardling1995Chaos}). However, the mode energy cannot grow forever. At some point, the mode energy will experience fast nonlinear damping. Following \citet{ELCVickLaiAnderson2019_42}, we model the rapid onset of nonlinear damping by reducing the mode energy to a residual value ($E_{\alpha,\mathrm{resid}}$) whenever the mode energy exceeds a threshold ($E_{\alpha,\mathrm{max}}$). We adopt the fiducial values
\begin{equation}
\papermath{E_{\alpha,\mathrm{max}}=0.005\,\frac{Gm^2}{R},\qquad
E_{\alpha,\mathrm{resid}}=10^{-4}\,\frac{Gm^2}{R}.}
\label{eq:source-151}
\end{equation}
Thus, if $|c_{\alpha, k}^-|^2>E_{\alpha,\mathrm{max}}/|E_{B,0}|$, we reduce $|c_{\alpha, k}^-|$ to $(E_{\alpha,\mathrm{resid}}/|E_{B,0}|)^{1/2}$ (while perserving the phase) and then continue the mode evolution to the next orbit. We find that individual evolution trajectories can depend on the threshold and residual energies; however, for a given set of initial conditions, the statistics of the evolution outcomes are not sensitive to the adopted values (see Section~\ref{sec:3.3} for theoretical analysis).

For a specified $P_0$, we set the initial pericenter $r_{p,0}=\eta_0r_t$ by 
\begin{equation}
\omega_\alpha|\Delta P_1|\simeq\frac32\omega_\alpha P_0|\Delta c_{\alpha}(\eta_0)|^2=\mu,\quad\mu=0.3.
\label{eq:source-181}
\end{equation}
This starts the calculation just outside the region of chaotic tides, typically at $\eta_0\lesssim5$. We have verified that reducing $\mu$ further has little effect on the evolution statistics. Each simulation starts with the apocenter scattering step before the first tidal passage.

\subsection{Evolution Outcomes}\label{sec:2.3}

Gravitational-wave (GW) emission is absent from the scattering and tidal map of Sections~\ref{sec:2.1} and \ref{sec:2.2}. It removes orbital energy and angular momentum and becomes important for sufficiently small $a$ and $r_p$. For $e\simeq1$ and $m\ll M$, the orbit-averaged semimajor-axis decay time is \citep{ELCPeters1964_31}
\begin{equation}
\papermath{\begin{aligned}
t_\mathrm{GW}&\equiv\left|\frac{a}{\dot a}\right|_\mathrm{GW}
\simeq\frac{12\sqrt2}{85}\frac{c^5 a^{1/2}r_p^{7/2}}{G^3M^2m}\\
&\simeq10^8~\mathrm{yr}
\left(\frac{a}{r_h}\right)^{1/2}\left(\frac{r_p}{r_t}\right)^{7/2},
\end{aligned}}
\label{eq:gw-decay-timescale}
\end{equation}
where $c$ is the speed of light (to be distinguished from the mode amplitude $c_\alpha$), and the numerical estimate uses the fiducial parameters of Section~\ref{sec:2}. Comparing this with the angular-momentum relaxation time in Eq.~\eqref{eq:source-53} gives
\begin{equation}
\papermath{\frac{t_\mathrm{GW}}{t_J}\simeq\frac{1}{3}
\left(\frac{r_p}{r_g}\right)^{5/2}\left(\frac{a}{r_h}\right)^{5/4},}
\label{eq:source-75}
\end{equation}
with $r_g=GM/c^2$. The two timescales are equal at the critical semimajor axis 
\begin{equation}
\papermath{\frac{a_\mathrm{GW}(r_p)}{r_h}\simeq1.1\times10^{-3}\eta^{-2}.}
\label{eq:source-81}
\end{equation}
For $a<a_\mathrm{GW}$, GW emission dominates the subsequent orbital evolution and the star enters the stellar EMRI regime \citep[see][]{ELCSariFragione2019_33,ELCPanLai2026_35}.

We terminate a ``scattering+tides" evolution when one of the following conditions is statisfied:
\begin{enumerate}[label=(\arabic*)]
\item $a<a_\mathrm{GW}(r_p)$: the star enters the GW-dominated regime and is classified as a stellar EMRI.
\item $r_p\le r_t$: a single scattering step carries the star directly to the full-disruption boundary, producing a TDE.
\item $r_t<r_p\le2r_t$: the star reaches the partial-disruption boundary and is classified as an rpTDE.
\item $e<0.9$: the orbit leaves the highly eccentric regime in which the map applies. We call this outcome circularization and describe the further evolution of such events in Section~\ref{sec:3.1}.
\end{enumerate}

\subsection{Representative Orbital Evolution Trajectories}\label{sec:2.4}

\begin{figure*}[tp]
\centering
\includegraphics[width=0.85\textwidth]{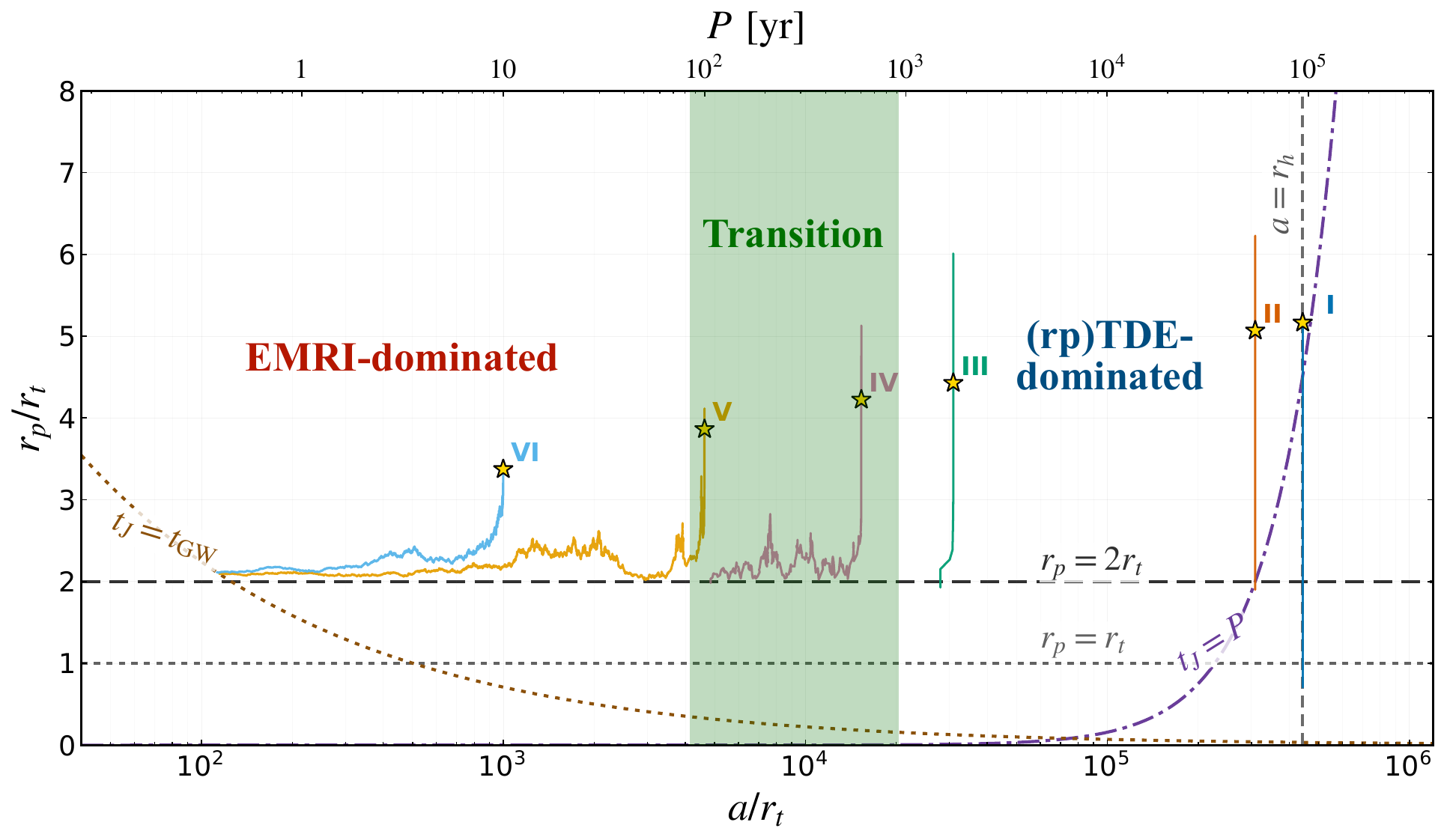}
\caption{Representative evolutionary trajectories in the $(a,r_p)$ phase space. The horizontal axes show $a/r_t$ and the corresponding orbital period $P$. The vertical axis shows $r_p/r_t$. The lines $r_p=2r_t$ and $r_p=r_t$ mark the adopted rpTDE and full-TDE boundaries. The region to the left of the $t_J=t_\mathrm{GW}$ line is the GW-dominated EMRI region, while the $t_J=P$ line marks the empty/full loss-cone boundary. The initial conditions fall approximately into the (rp)TDE-dominated and EMRI-dominated regions separated by a transition region. Trajectories I --VI sample different initial semimajor axes, with the star symbols marking their starting points. Trajectory I starts at $a_0=r_h$ and immediately undergoes full disruption. Trajectory II starts at $a_0=a_\mathrm{full}$, where $R_J=t_J/P=1$ at $r_p=2r_t$. It crosses the rpTDE boundary before any visible orbital shrinkage. Trajectory III reaches an rpTDE after several orbits with a small decrease in semimajor axis (due to dynamical tides). In trajectory IV, gravitational scattering competes with dynamical tides, allowing substantial tidal shrinkage in $a$ before the rpTDE.  The initial conditions in this transition region also have an appreciable probability of evolving into an EMRI. Trajectories V and VI lie in the EMRI-dominated region, with trajectory VI starting at a shorter period. In both V and VI, once tides become important, diffusion in $r_p$ is rapidly suppressed and orbital shrinkage dominates the evolution.}\label{fig:2}
\end{figure*}

We now consider evolutionary trajectories for stars with initial semimajor axes $a_0$ ranging from $a_\mathrm{GW}$ to $r_h$. Figure~\ref{fig:2} shows several examples.  For $a_0\sim r_h$, the orbit is near the full loss-cone regime, and the star can be disrupted within a few orbits before dynamical tides have an appreciable effect. For $a_0\lesssim a_\mathrm{full}$, the orbit lies in the empty loss-cone regime and can undergo many pericenter passages during which dynamical tides can extract orbital energy before the pericenter reaches $2r_t$. The resulting orbital shrinkage reduces the characteristic scattering-induced change $|\Delta\boldsymbol J|$ per orbit because $\sigma_J\propto P^{3/4}$ (see Eqs.~\eqref{eq:source-189'} and \eqref{eq:source-189}). If angular-momentum diffusion is inefficient before reaching the rpTDE boundary, tidal shrinkage is expected to carry the orbit into the EMRI region. 

As the initial semimajor axis decreases from $r_h$, $R_J=t_J/P$ increases from below unity to well above unity, and the evolutionary outcomes change from immediate TDEs to rpTDEs and, at shorter periods, to predominantly EMRIs.  Since angular-momentum diffusion is stochastic, each trajectory in Figure~\ref{fig:2}  represents one possible evolution for the same initial $(a,r_p)$ values.

The (rp)TDE-dominated examples in Figure~\ref{fig:2} have orbital periods of thousands to tens of thousands of years, far longer than the few-year recurrence intervals of the observed rpTDE candidates \citep[see][]{ELCPanLai2026_35}. Such long intervals prevent the identification of repeated flares over the current observing baselines. An individual flare may also be difficult to distinguish from a full TDE because partial and full disruptions can produce similar light curves \citep{ELCCLiuYarzaRamirezRuiz2025_19}.  The trajectories, together with the outcome fractions in Figure~\ref{fig:6}, illustrate the difficulty of producing observable short-period rpTDEs through the combined effects of gravitational scattering and dynamical tides.

The trajectories in Figure~\ref{fig:2} also show why the evolutionary outcomes are sensitive to the adopted disruption boundary. A trajectory that changes from evolution dominated by pericenter diffusion to rapid tidal shrinkage turns from nearly vertical to nearly horizontal in the $(a,r_p)$ phase space. A trajectory that crosses the boundary during its vertical segment reaches an rpTDE with $a_0/a_f$ (where $a_f$ is the final semimajor axis) close to unity, whereas one that turns toward smaller $a$ before hitting the rpTDE boundary may instead become an EMRI with much larger $a_0/a_f$. Because the rpTDE threshold need not coincide exactly with $r_p=2r_t$ \citep{ELCGuillochonRamirezRuiz2013_16,ELCGuillochonRamirezRuiz2015Erratum,ELCRyu2020_17,ELCBroggi2024_34}, the uncertainty in this threshold affects the evolutionary outcome.\footnote{Section~\ref{sec:4.2} illustrates how stellar structural evolution changes this picture.  Stellar expansion caused by tidal heating increases the effective tidal radius $r_{t,\mathrm{eff}}$. Even at a fixed $r_p$, the star then approaches the expanding rpTDE boundary, making disruption more readily attainable.}

In Section~\ref{sec:3.3}, we quantify the prevalence of these different outcomes and their dependence on $a_0$.

\section{Monte Carlo Simulations and Evolution Statistics}\label{sec:3}

In this section, we carry out Monte Carlo simulations to determine the statistics of the various outcoms (see Sections \ref{sec:2.3} and \ref{sec:2.4}). The results of outcome fractions and orbital shrinkage allow us to test an analytic shrinkage estimate and calculate the rpTDE formation-rate enhancement due to tides. In this section, we hold the stellar structure fixed during the evoution. The effect of stellar response is treated separately in Section~\ref{sec:4}.

\subsection{Simulation Setup}\label{sec:3.1}

We use two sets of Monte Carlo simulations with the SMBH--NSC parameters of Section~\ref{sec:2}: The first set resolves the distribution of orbital shrinkages at the fixed initial periods of $50$, $200$, and $1000$ years. For each initial condition, we evolve 20,000 independent random realizations for at most $10^7$ orbits each (typically corresponding to Hubble timescale). The run that end as either a(an) (rp)TDE or EMRI are recorded; the runs that extend to $10^7$ orbits without realizing either outcome are classified as unresolved. We measure the cumulative net energy transferred from the orbit to stellar oscillations as 
\begin{equation}\label{eq:transfer-energy}
\Delta\tilde E_\alpha\equiv\frac{E_{B,0}-E_{B,f}}{|E_{B,0}|}=a_0/a_f-1,
\end{equation} 
where $E_B=-GMm/(2a)$, and $a_0$ and $a_f$ are the initial and final semimajor axes. 

The second simulation set spans the initial semimajor-axis $a_0$ interval from $a_\mathrm{GW}(2r_t)$ to $r_h$, with $100$ bins uniformly spaced in $\ln a_0$. At each bin, we evolve $1000$ independent realizations. For this simulation ensemble, the outcomes include (rp)TDE, EMRI, or circularization. Circularization marks escaping from the highly-eccentric regime where the algebraic map is valid, according to the criterion in Section~\ref{sec:2.3}. For the orbits that circularized, we treat them as returning to the cluster reservoir. Our prescription assumes that relaxations in the cluster erase the memory of stars of the previous high-eccentricity excursion, and that the same star may come back on the highly-eccentric orbit after $t_E$ timescale. We therefore ramdomly draw a new initial condition for these stars and restart the map. We allow up to ten circularizations per realization, typically corresponding to the Hubble timescale. Any stars that do not reach rpTDE or EMRI are classified as survived, and we have verified that their contribution to the total case number is negligible.

\subsection{Energy Transfer and Orbital Shrinkage}\label{sec:3.2}

\begin{figure}
\centering
\includegraphics[width=0.95\linewidth]{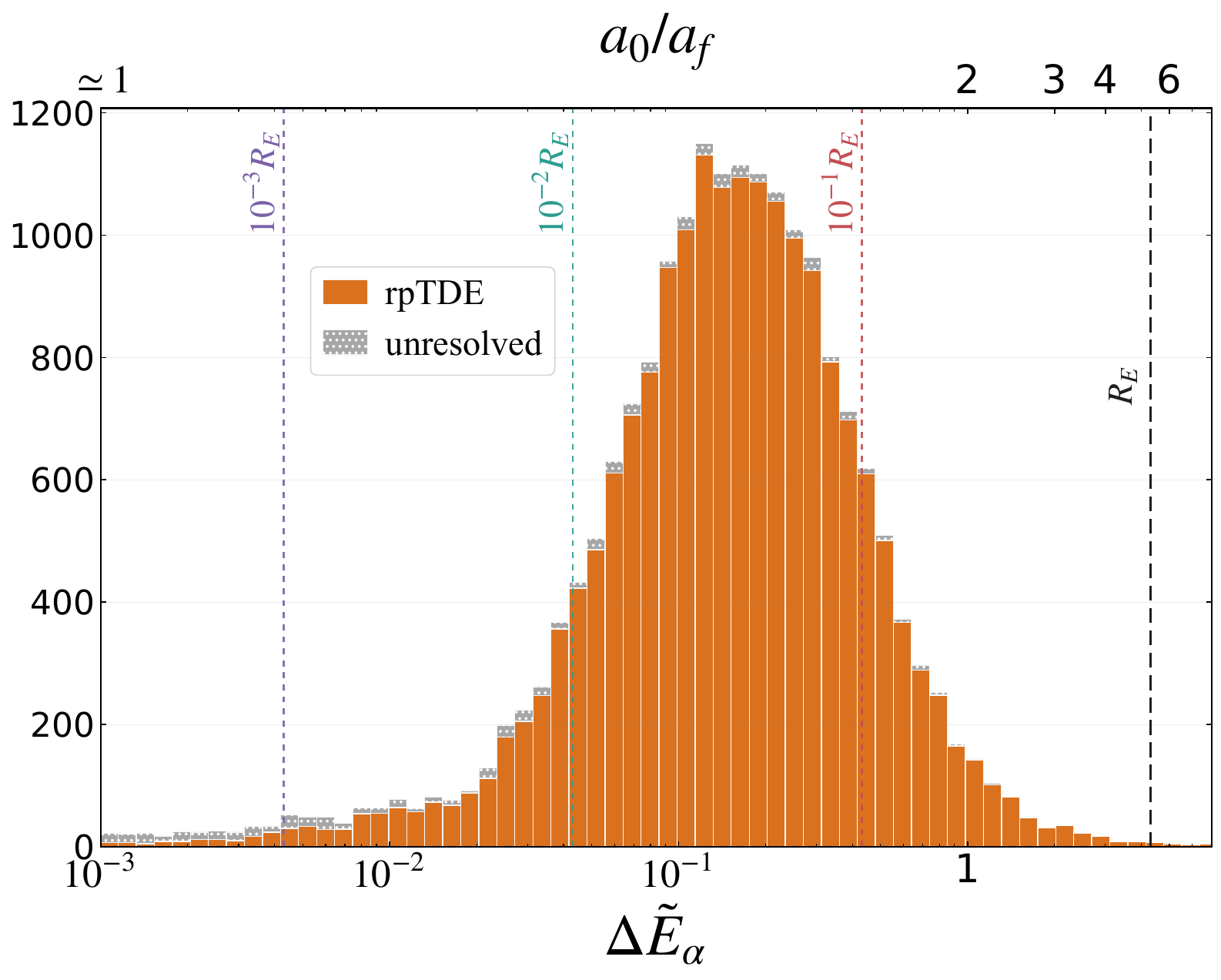}
\caption{Distribution of the cumulative net energy transfer $\Delta\tilde E_\alpha$ (see Eq.~\eqref{eq:transfer-energy}) at the end of evolution for simulations with a fixed initial period of $1000$ years. The lower horizontal axis shows $\Delta\tilde E_\alpha$, and the upper axis shows the semimajor-axis shrinkage factor $a_0/a_f$. The sample contains 20,000 realizations, each evolved for at most $10^7$ orbits with the circularization cutoff disabled (i.e., we do not apply the criterion for circularization). The bars of different colors indicate different outcomes; there is no EMRI outcome in this figure. The reference vertical lines mark dimensionless energy transfers of $(10^{-3},10^{-2},10^{-1},1)\,R_E$, where $R_E$ is defined as $R_E\equiv {Gm^2}/{(R|E_{B,0}|)}$ and $|E_{B,0}|$ is the initial orbital binding energy; the $R_E$ vertical line corresponds to $\Delta E_\alpha=Gm^2/R$}\label{fig:3}
\end{figure}

\begin{figure}
\centering
\includegraphics[width=0.95\linewidth]{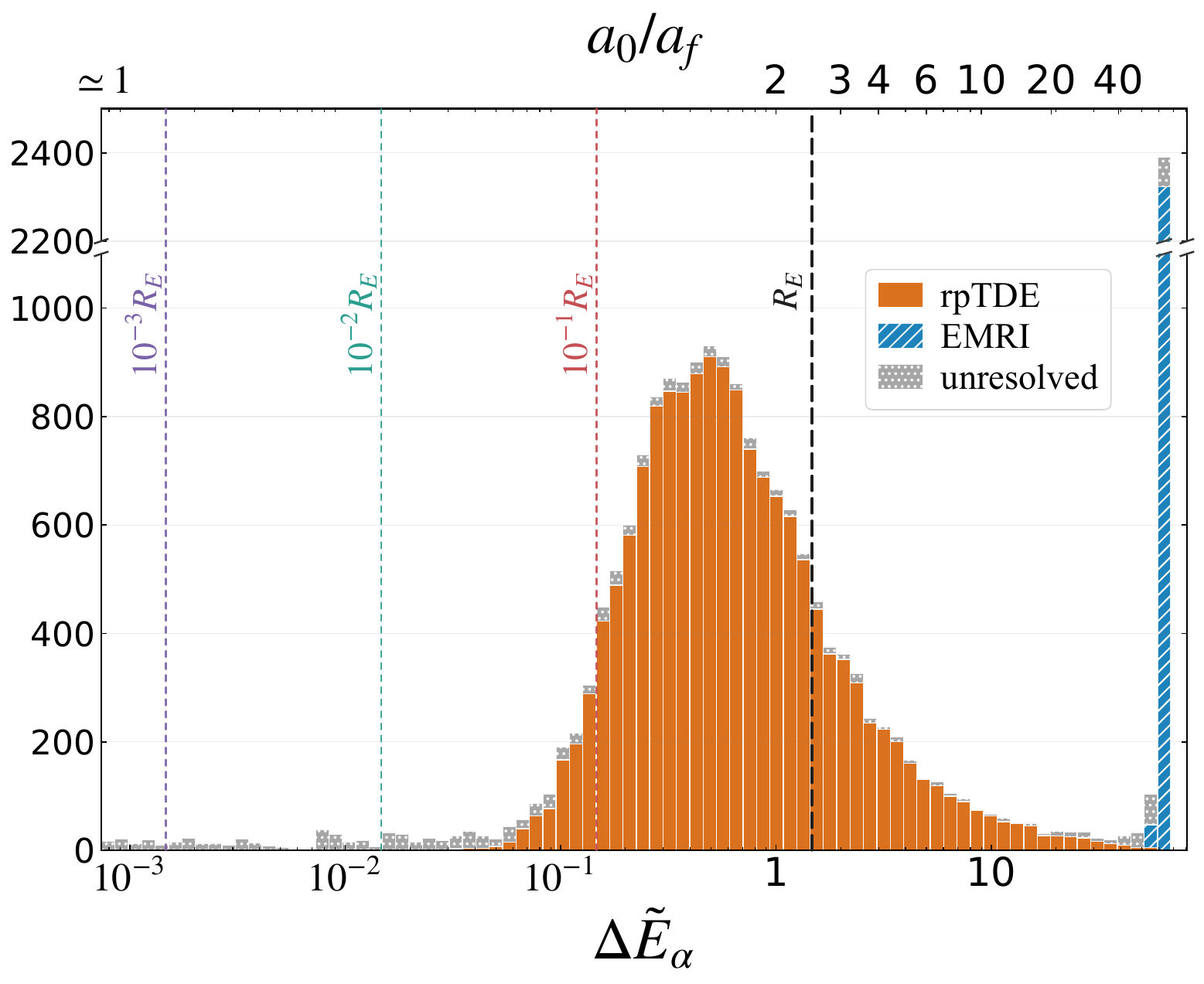}
\caption{Same as Figure~\ref{fig:3}, but for an initial orbital period of $200$ years. Note that the vertical axis has a break between 1100 and 2200.}\label{fig:4}
\end{figure}

\begin{figure}
\centering
\includegraphics[width=0.95\linewidth]{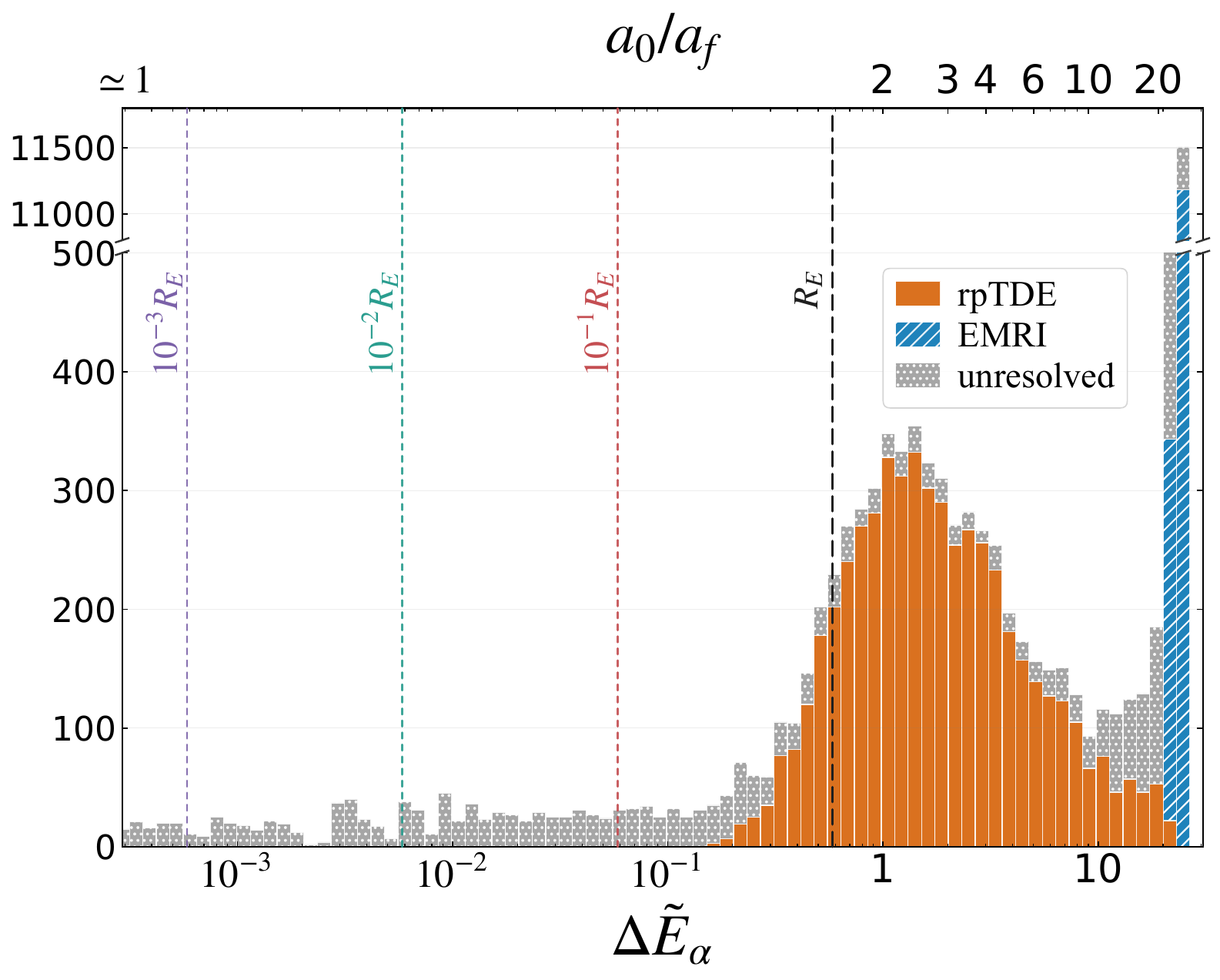}
\caption{Same as Figure~\ref{fig:3}, but for an initial orbital period of $50$ years. Note that the vertical axis has a break between 500 and 11000.}\label{fig:5}
\end{figure}

Figures~\ref{fig:3}--\ref{fig:5} show the distributions of $\Delta\tilde E_\alpha$ for the three fixed-period ensembles ($P_0 = 1000, 200, 50$ years), with colors distinguishing the outcomes. There are almost no full TDEs for these initial periods. For $P_0=1000$ years, the evolution outcomes are dominated by rpTDEs, with $\Delta\tilde E_\alpha\lesssim 1$ (see Figure \ref{fig:3}). For $P_0=200$ and $50$ years, the EMRI outcomes become possible, with $\Delta\tilde E_\alpha$ peak at $\gtrsim 10$ (see Figures \ref{fig:4} and \ref{fig:5}). Such large $\Delta \tilde E_\alpha$ arises because their evolution terminates at $a_\mathrm{GW}$. However, a real star is unlikely to survive throughout this evolution unless efficient cooling removes much of the deposited energy \citep{ELCAlexanderMorris2003_46,ELCLiLoeb2013_45,ELCPZYaoQuataert2026_47}. The large values of $\Delta \tilde E_\alpha$ for the EMRI outcomes identify a limitation of the fixed-stellar-structure model (see Section~\ref{sec:4}).

A substantial fraction of rpTDE outcomes also involve energy transfer comparable to the stellar binding energy. Such large energy transfer, if not radiated away efficiently, can still significantly alter the stellar structure before the first partial disruption. 

\subsection{Outcome Fractions and Orbital Shrinkage}\label{sec:3.3}

\begin{figure*}[tp]
\centering
\includegraphics[width=0.85\textwidth]{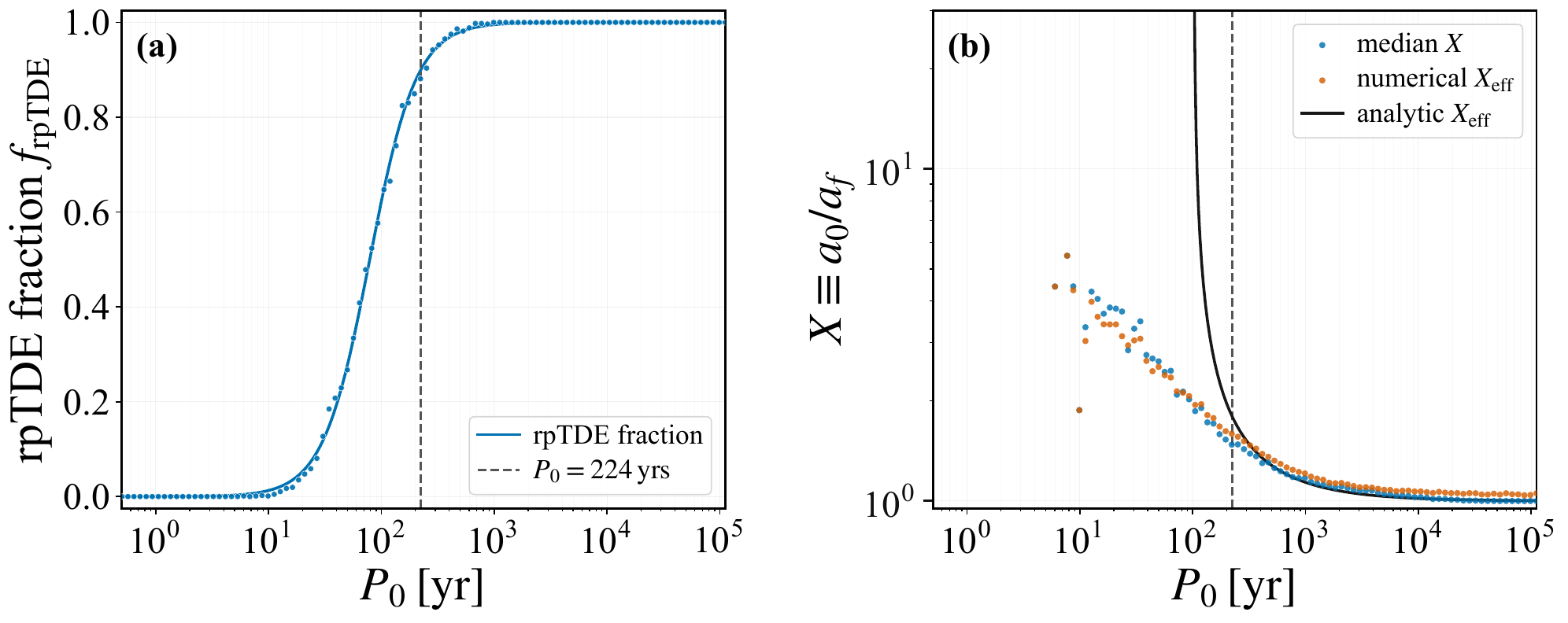}
\caption{Outcome fractions (left) and orbital shrinkage (right) as a function of the initial period $P_0$. The numerical results are obtained by Monte Carlo simulation, with 1000 independent runs for each initial period. In the left panel, the rpTDE fraction is computed from $f_\mathrm{rpTDE}=N_\mathrm{rpTDE}/(N_\mathrm{rpTDE}+N_\mathrm{EMRI})$, and we neglect the circularized outcomes. Points show the numerical data, and the curve shows the fit. In the right panel, we compare the analytic $X_\text{eff}\equiv \langle X^{-5/4}\rangle^{-4/5}$ (black curve; given by Eqs.~\eqref{eq:source-311} and \eqref{eq:source-317}) with the numerical $X_\text{eff}$ (orange points) and median $X$ (blue points). In both panels, the gray dotted line marks the initial period at which $f_\mathrm{rpTDE}=90\%$.}\label{fig:6}
\end{figure*}

Figure~\ref{fig:6} shows the rpTDE/EMRI outcome fractions and the statistics of orbital shrinkage across the full initial-period range. The left panel gives the rpTDE fraction $f_\mathrm{rpTDE}=N_\mathrm{rpTDE}/(N_\mathrm{rpTDE}+N_\mathrm{EMRI})$, which decreases toward shorter initial periods, quantifying the transition from rpTDE-dominated to EMRI-dominated evolution illustrated in Section~\ref{sec:2.4}. For the trajectories that reach rpTDEs, we denote the orbital shrinkage by $X\equiv a_0/a_f$; the statistics of $X$ are characterized by its median and by $X_\text{eff}\equiv\langle X^{-5/4}\rangle^{-4/5}$ (see Appendix \ref{sec:appendix-a}). The right panel compares these numerical statistics with the analytic estimate of $X_\text{eff}$ developed in Appendix \ref{sec:appendix-a}. From the figure, we see that the analytic estimate agrees well with the numerical results in the rpTDE-dominated region, and EMRIs begin to dominate the outcomes at initial periods where the analytic estimate breaks down (see Appendix \ref{sec:appendix-a} for details). 

\subsection{Formation Rate Enhancement}\label{sec:3.4}

To determine how tidal shrinkage changes the rpTDE formation rate, we conduct the outcome statistics using the supply of initial orbits from the NSC. We test whether the tidal transport from larger orbits appreciably increases the short-period rpTDE rate.

Stochastic evolution (because of the random walk of the angular momentum) allows a given initial semimajor axis $a_0$ to produce a range of final values $a_f$ after tidal interactions, and the same $a_f$ can originate from different initial orbits. An observed rpTDE candidate with a specific recurrence period typically constrains the orbital semi-major axis and pericenter distance. These constraints do not uniquely determine the initial condition ($a_0$ and $r_{p,0}$), so a characteristic shrinkage factor is insufficient for the rate calculation. We instead estimate the cumulative transition kernel for rpTDEs with periods $P_f$ less than $P_\mathrm{max}$:
\begin{equation}
Q(P_\mathrm{max};a_0)=\mathrm{Prob}\big(\mathrm{rpTDE},\,P_f\le P_\mathrm{max}\mid a_0\big)
\label{eq:source-236}
\end{equation}
from our Monte Carlo simulation ensembles. Integrating the kernel over contributions from different $a_0$ gives the cumulative rpTDE rates $\Gamma_0(P\le P_\mathrm{max})$ without tides and $\Gamma_\mathrm{tide}(P\le P_\mathrm{max})$ with tides. The initial stellar supply rate from the NSC is uniform in $a_0$, so the normalization factor for each rate cancels in the ratio, we thus define the enhancement factor of cumulative rpTDE formation rate as
\begin{equation}
\begin{aligned}
\mathcal B(P_\mathrm{max})
&\equiv\frac{\Gamma_\mathrm{tide}(P\le P_\mathrm{max})}
{\Gamma_0(P\le P_\mathrm{max})}\\
&=\frac{\displaystyle\int_{a_\mathrm{GW}(2r_t)}^{r_h}
Q_\mathrm{tide}(P_\mathrm{max};a_0)\,\mathrm{d}a_0}
{\displaystyle\int_{a_\mathrm{GW}(2r_t)}^{r_h}
Q_0(P_\mathrm{max};a_0)\,\mathrm{d}a_0}.
\end{aligned}
\label{eq:source-242}
\end{equation}
Neglecting tides and circularization gives the analytic baseline $Q_0(P_\mathrm{max};a_0)=\Theta(a_\mathrm{max}-a_0)$, where $\Theta$ is the Heaviside function, and $a_\mathrm{max}$ is the semimajor axis associated with $P_\mathrm{max}$. For $a_\mathrm{GW}(2r_t)<a_\mathrm{max}\le r_h$, the denominator is then $a_\mathrm{max}-a_\mathrm{GW}(2r_t)$, yielding
\begin{equation}
\mathcal B(P_\mathrm{max})
=\frac{\displaystyle\int_{a_\mathrm{GW}(2r_t)}^{r_h}Q_\mathrm{tide}(P_\mathrm{max};a_0)\,\mathrm{d}a_0}{a_\mathrm{max}-a_\mathrm{GW}(2r_t)},
\label{eq:source-248}
\end{equation}
For our numerical sampling (the second simulation setup; see Section \ref{sec:3.1}), we divide $\ln a_0$ into $N(=100)$ equal bins and simulate $N_i(=1000)$ independent realizations for each bin at midpoint $a_{0,i}$, where $i$ labels the initial bin. Each bin carries the integration weight $\Delta a_{0,i}\simeq a_{0,i}\Delta\ln a$. Let $N_{ji}^{(\mathrm{tide})}$ and $N_{ji}^{(0)}$ count rpTDEs that start in bin $i$ and end in bin $j$, with and without tides. Suppose the $a_\mathrm{max}$ falls in bin $h$. The discrete approximation to Eq.~\eqref{eq:source-248} is then
\begin{equation}
\mathcal B_h=
\frac{\displaystyle\sum_{i=1}^N\sum_{j=1}^h
a_{0,i}\Delta\ln a\,\left(\dfrac{N_{ji}^{(\mathrm{tide})}}{N_i}\right)}
{\displaystyle\sum_{i=1}^N\sum_{j=1}^h
a_{0,i}\Delta\ln a\,\left(\dfrac{N_{ji}^{(0)}}{N_i}\right)}.
\label{eq:source-254}
\end{equation}
We also check the denominator separately because these realizations include circularization cases, so the finite-grid result may not be equal to the analytic baseline. In our numerical tests with the circularization--reset prescription in Section \ref{sec:3.1}, the denominator of Eq.~\eqref{eq:source-254} converges towards $(a_\mathrm{max}-a_\mathrm{GW}(2r_t))$ as $N$ increases. We therefore use the analytic denominator in the full calculation and simulate only the ensembles with tides. Sampling uncertainties of initial conditions are estimated as $68\%$ bootstrap intervals from $1000$ independent resamples \citep{ELCEfron1979_63}.

\begin{figure}[tp]
\centering
\includegraphics[width=0.95\linewidth]{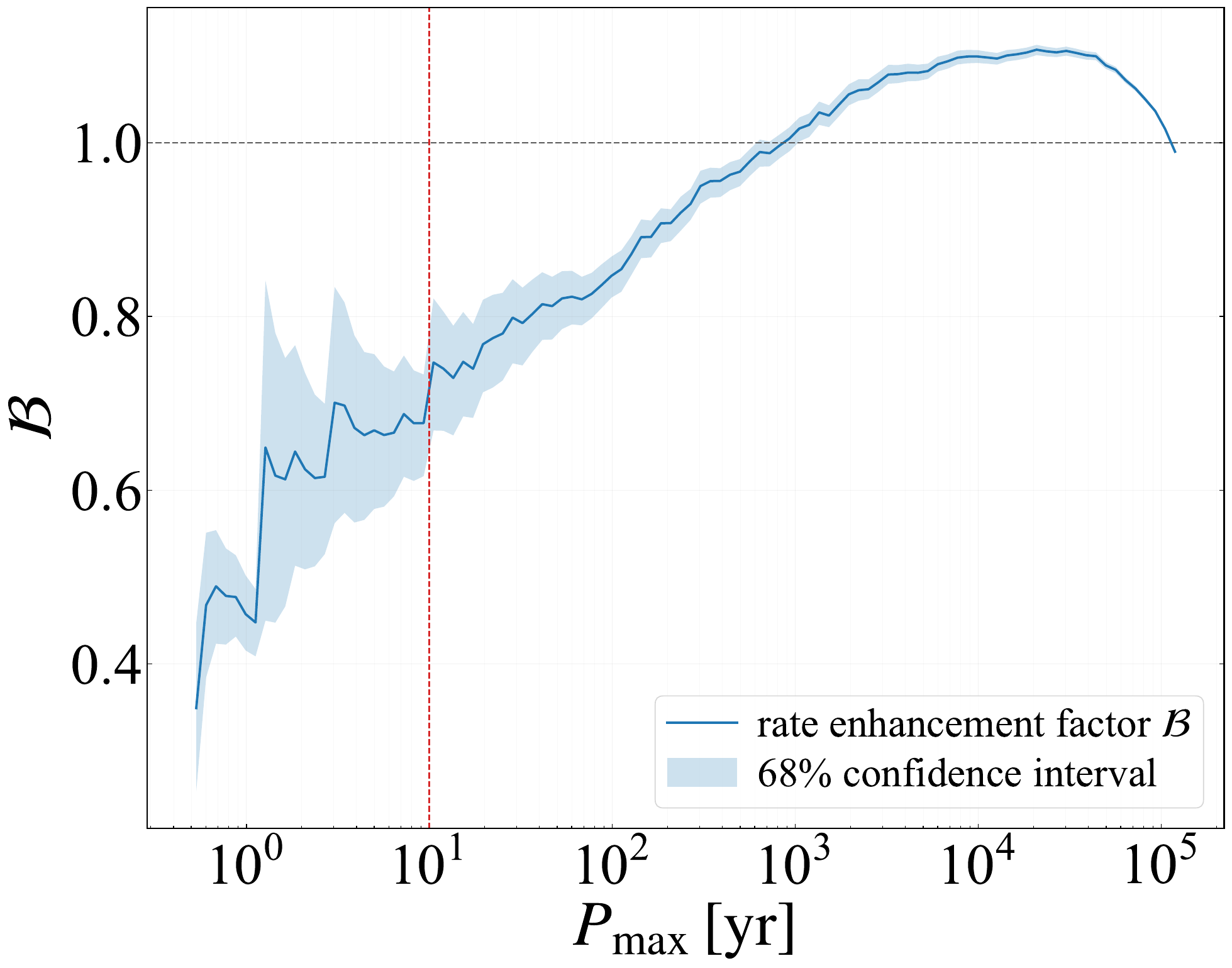}
\caption{Enhancement factor of the rpTDE rate due to tides (relative to the rate inferred from the two-body relaxation alone) for recurrence periods $P_f\le P_\mathrm{max}$. The horizontal axis spans the periods corresponding to semimajor axes from $a_\mathrm{GW}(2r_t)$ to $r_h$. The solid curve shows $\mathcal B(P_\mathrm{max})$, and blue shading gives the $68\%$ bootstrap interval from $1000$ resamples. The red dashed line marks $P_\mathrm{max}=10\ \mathrm{yr}$ as a characteristic upper limit to currently observable recurrence periods of rpTDEs.}\label{fig:7}
\end{figure}

Figure~\ref{fig:7} shows the rate enhancement factor $\mathcal B$ due to tides as a function of $P_\mathrm{max}$. We see that $\mathcal B$ exceeds unity only for maximum periods longer than a few hundred years, which is in the rpTDE-dominated region, and approaches unity at the outer boundary $r_h$. In the EMRI-dominated (short-period) region, tides instead suppress the rate ($\mathcal B<1$). Contrary to the estimate given by \citet{ELCPanLai2026_35}, we find that tidal shrinkage cannot resolve the shortage of short-period rpTDEs in the empty loss-cone channel. The main reason is that the tidal effect significantly reduce the fraction of rpTDEs, relative to the stellar EMRI outcomes at short periods (see Figure \ref{fig:6}). In our tests, varying the adopted $a_\mathrm{GW}$ and $r_h$ has little effect on the shape or amplitude of the rate enhancement curve.

In summary, the rate enhancement factor reflects the effects of supplying rpTDEs from larger orbits and changing potential rpTDEs into EMRIs. At short periods, tides drive most potential rpTDEs to EMRIs and reduce $\mathcal B$. At longer periods, tides redistribute different rpTDEs among semimajor axes without substantially changing the overall TDE rate. The cumulative enhancement remains only slightly above unity, and approaches unity at $r_h$, which represents the conservation of the total number of stars in the NSC.

\section{Effects of Stellar Expansion}\label{sec:4}

Our calculations in Section \ref{sec:3} assume that the structure of the star is fixed during its orbital evolution. However, the results from Section \ref{sec:3.2} suggest that a significant amount of energy can be dissipated in the star. We now examine the consequences of stellar response with a simple prescription for tidal heating and expansion.

\subsection{A Minimal Prescription for Stellar Response}\label{sec:4.1}

We apply the $\gamma=5/3$ polytropic stellar model, whose total internal and gravitational energy is $-3Gm^2/(7R)$ \citep{ELCKippenhahnWeigertWeiss2012_B2}. We approximate the heat deposited in each nonlinear dissipation process by the amount $(E_{\alpha,\mathrm{max}}-E_{\alpha,\mathrm{resid}})$. We further assume that rapid internal transport distributes the heat throughout the star, producing uniform heating and expansion.

Neglecting any mass loss due to tidal heating, radiation can offset the deposited heat. The cooling time depends on how the tidal heat is generated, where it is deposited, and how it is partitioned among radiation, possible mass ejection, and stellar expansion. We parametrize the cooling time by 
\begin{equation}
\begin{aligned}
t_\mathrm{cool}&=\frac{Gm^2}{R L_\star}\\
&\simeq 8.2\times10^{3}\,\mathrm{yr}
\left(\frac{m}{M_\odot}\right)^2
\left(\frac{R}{R_\odot}\right)^{-1}
\left(\frac{L_\star}{0.1L_\mathrm{Edd}}\right)^{-1},
\end{aligned}
\label{eq:source-351}
\end{equation}
where $L_\mathrm{Edd}$ is the Eddington luminosity for solar-type stars. We adopt $L_\star=0.1L_\mathrm{Edd}$ and keep the resulting cooling time fixed as the star expands. 

To incorporate heat-induced stellar expansion in our algebraic model, we denote the heat retained after the $k$th iteration by $\mathcal H_k$; this heat reservoir determines the expansion in our model. In our uniform-expansion prescription, the effective stellar radius $R_{\mathrm{eff},k}$ satisfies
\begin{equation}
-\frac{3}{7}\frac{Gm^2}{R_{\mathrm{eff},k}}
=-\frac{3}{7}\frac{Gm^2}{R}+\mathcal H_k,
\label{eq:source-357}
\end{equation}
so that the effective stellar and tidal radii increase by the same factor:
\begin{equation}
\frac{R_{\mathrm{eff},k}}{R}=\frac{r_{t,\mathrm{eff},k}}{r_t}=\left(1-\frac{7}{3}\frac{\mathcal H_k R}{Gm^2}\right)^{-1}.
\label{eq:radius-expansion}
\end{equation}
Here $R$ and $r_t$ remain the initial radii. This extension changes the rpTDE boundary to $r_p\simeq 2r_{t,\mathrm{eff}}$. 

To evolve the retained heat, we add the contribution from each nonlinear reset and approximate radiative cooling by exponential decay on the cooling timescale. Then the update of deposited heat between each orbit is
\begin{equation}
\mathcal H_k=\mathcal H_{k-1}
\exp~\left(-\frac{P_{k-1}}{t_\mathrm{cool}}\right)+\delta_k
(E_{\alpha,\mathrm{max}}-E_{\alpha,\mathrm{resid}}),
\label{eq:source-365}
\end{equation}
where $\delta_k=1$ if nonlinear dissipation is triggered at the $k$th iteration and $\delta_k=0$ otherwise. We take $\mathcal H_0=0$ as the initial condition. 

We keep the initial stellar parameters in the mode frequency, overlap integral, tidal-kick prescription, and dissipation thresholds. The calculation thus isolates the effect of an expanding tidal disruption boundary.

\subsection{Evolutionary Outcomes and Rate Enhancement}\label{sec:4.2}

We repeat the phase-space trajectory and rate calculations with this stellar expansion prescription to determine how the moving rpTDE boundary changes the outcomes.

\begin{figure*}[tp]
\centering
\includegraphics[width=0.85\textwidth]{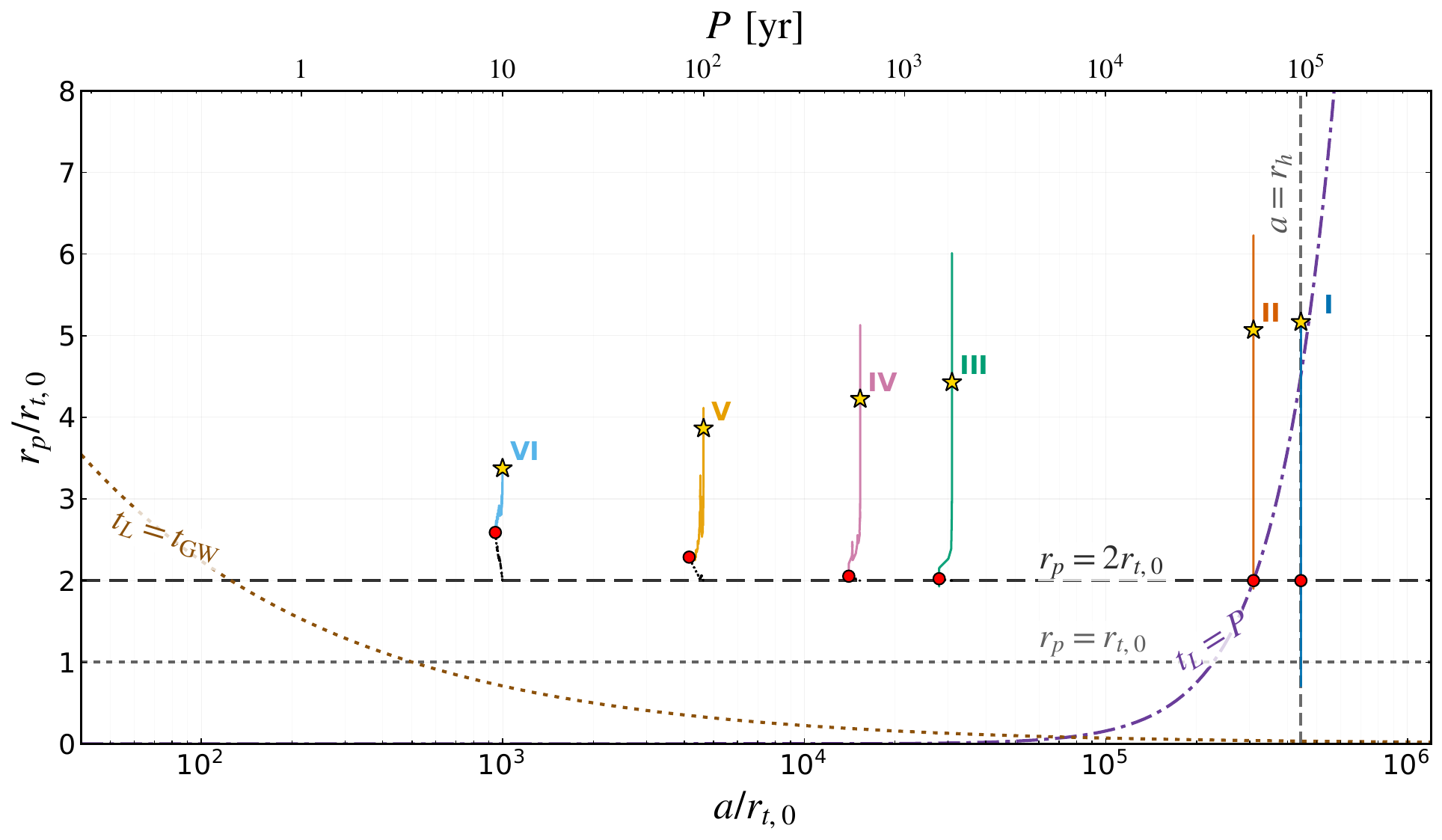}
\caption{Same as Figure~\ref{fig:2}, but with the stellar-expansion prescription of Section~\ref{sec:4.1}. Trajectories I–VI use the same conditions as in Figure~\ref{fig:2}, and all six reach the effective rpTDE boundary ($r_p=2r_{t,\mathrm{eff}}$, the red dot). The black dotted tracks show the time-ordered effective rpTDE boundary points $(a_k/r_{t,0},\,2r_{t,\mathrm{eff},k}/r_{t,0})$. Each boundary point in the phase space has the same semimajor axis as its corresponding orbital point. All orbital lengths are normalized to the initial tidal radius $r_{t,0}$.}\label{fig:8}
\end{figure*}

Figure~\ref{fig:8} shows representative trajectories in $(a,r_p)$ phase space for the same cases as Figure \ref{fig:2}. For the initial conditions that evolve towards EMRIs, stellar expansion terminates the phase trajectories to produce the rpTDE outcomes. The amount of stellar expansion depends on the initial orbit. The effective radius changes little for trajectories already in the rpTDE-dominated region. Stars whose initial orbits lie in the EMRI-dominated region typically increase in radius by tens of percent, before they hit the new rpTDE boundary.

\begin{figure}[tp]
\centering
\includegraphics[width=0.95\linewidth]{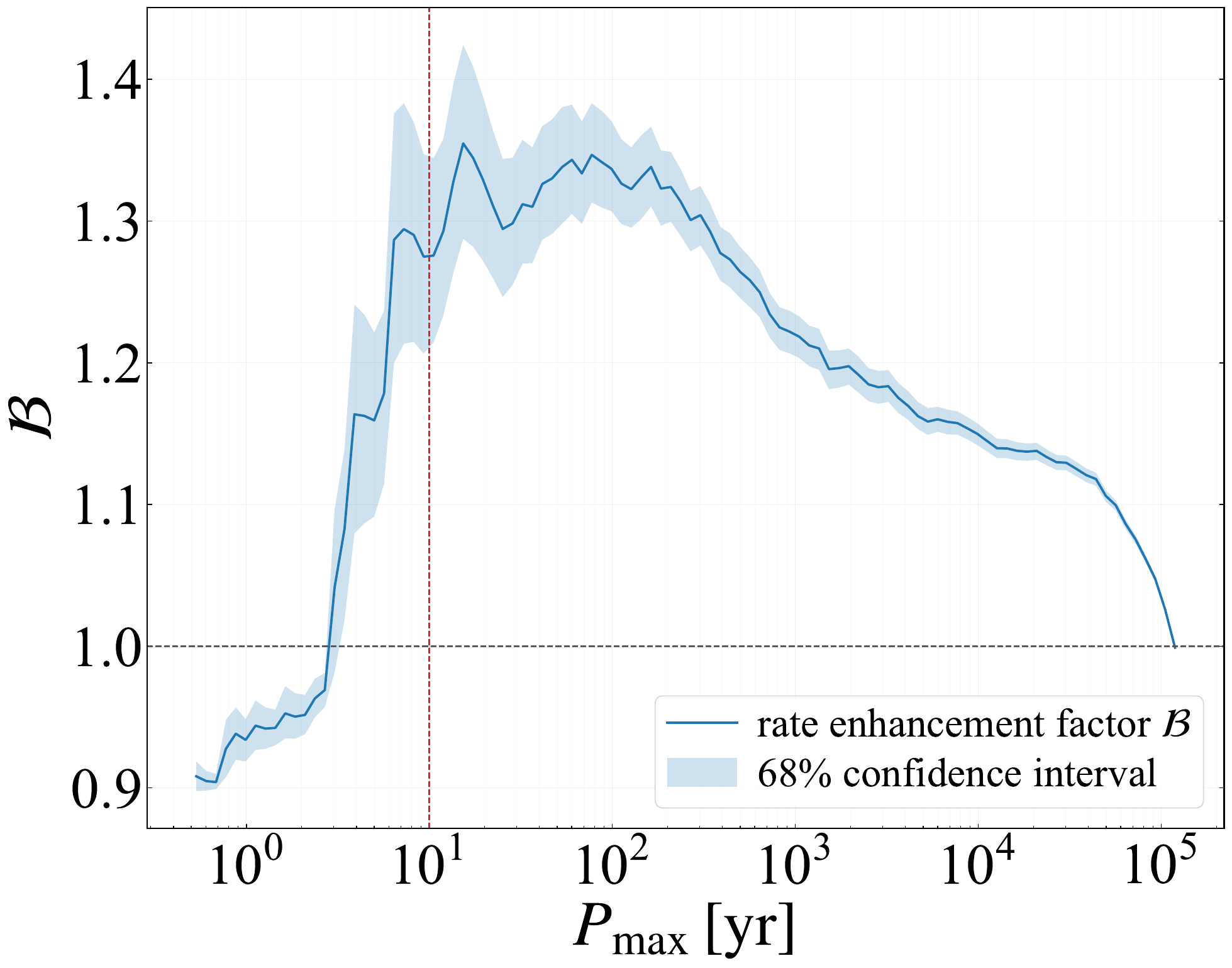}
\caption{Same as Figure~\ref{fig:7}, but with the stellar-expansion prescription of Section~\ref{sec:4.1}.}\label{fig:9}
\end{figure}

Figure~\ref{fig:9} shows the corresponding cumulative rate enhancement $\mathcal B$ as a function of the maximum period at disruption. Stellar expansion raises the peak enhancement above the fixed-structure result (see Figure \ref{fig:7}) and shifts it to periods of tens of years. Nevertheless, the rate increases by no more than several tens of percent. 

\section{Discussion}\label{sec:5}

Our results presented in Sections~\ref{sec:3} and \ref{sec:4} show that dynamical tides can strongly affect the evolution and fate of an individual star on an eccentric orbit around an SMBH, while not substantially increasing the rate of observable short-period rpTDEs. Here we discuss some of the caveats and uncertainties of our model, and potential future improvements.

First, we assume that nonresonant two-body relaxation dominates the evolution of the star's orbital angular momentum in a spherical NSC \citep{ELCMerritt2013_30,ELCKaurRomSari2025_70}. We have neglected the effects of resonant relaxation \citep{ELCRauchTremaine1996_51,ELCHopmanAlexander2006_52}. Vector resonant relaxation mainly changes the angular-momentum direction, whereas our spherical loss-cone boundary depends only on its magnitude. Scalar resonant relaxation arises from correlated torques over a finite coherence time. Including it would reduce the angular momentum evolution time by a factor of order a few. We do not expect this to introduce a qualitative change in our results.

Second, and most importantly, our treatment of the star's response to tidal heating is highly idealized. The results in Section~\ref{sec:3.2} show that the physical state of the star at disruption may strongly depend on its prior dynamical history. Indeed, in most simulated events leading to rpTDEs or stellar EMRIs, the net energy transferred to stellar oscillations is a non-negligible fraction of the stellar binding energy. The amount and location of energy deposition determine the star's structural response.

In Section~\ref{sec:3}, we assume that tidal dissipation does not change the stellar structure. This is equivalent to assuming that tidal heat is radiated away rapidly between successive pericenter passages. Section~\ref{sec:4} illustrates the effect of tidal-dissipation-induced stellar expansion on the orbital evolution by using a highly idealized homologous stellar expansion model. We see that once tidal orbital shrinkage suppresses pericenter diffusion, sustained heating can expand the star and increase the effective tidal radius $r_{t,\mathrm{eff}}$ until it reaches $r_{t,\mathrm{eff}}\simeq r_p/2$ at nearly fixed $r_p$, at which point rpTDEs may be initiated.

Overall, despite the idealized nature (in terms of the treatment of stellar evolution) of our models in Sections~\ref{sec:3} and \ref{sec:4}, the results indicate that stars producing rpTDEs with periods of a few years likely have undergone substantial heating and expansion before disruption. This thermal history is part of the rpTDE formation problem and should be included when specifying the initial conditions of stars for hydrodynamic simulations of rpTDEs. Future work will need to systematically examine the physics of nonlinear tidal dissipation \citep{ELCKumarGoodman1996,ELCWeinberg2012_43,ELCMacLeodVickLoeb2022_44} and the feedback of tidal heating on the orbital evolution. Some preliminary work has been done in these directions \citep{ELCPodsiadlowski1996,ELCAlexanderMorris2003_46,ELCLiLoeb2013_45,ELCPZYaoQuataert2026_47,ELCLauMcKeeverYu2026_48}.

Third, our study has focused on the dynamical evolution of stars up to the rpTDE boundary (i.e., $r_p\simeq 2 r_t$ or $r_p\simeq 2 r_{t,\mathrm{eff}}$). Reaching this boundary does not by itself establish that repeated flares can be sustained, and our study does not follow the subsequent mass transfer or partial disruption process. Indeed, mass loss at the pericenter may lead to stable mass transfer or runaway disruption. The stable mass loss of tidally heated stars could potentially better explain long sequences of stable flares such as the more than 30 observed in ASASSN-14ko \citep{ELCYWang2026_67}. We note that Roche-lobe overflow in eccentric binaries has been studied for evolving giants \citep{ELCMacLeod2013_23} and for lower-eccentricity orbits \citep{ELCLinialSari2023_69,ELCLinialQuataert2024_49,ELCChenLai2026_50}. Recent work using parameterized stellar-evolution calculations has explored similar mechanisms under several assumptions \citep{ELCPZYaoQuataert2026_47}, but the predicted mass-transfer rates appear to be too small to explain some known rpTDE candidates. Overall, both the stability of the mass transfer and its observable consequences remain uncertain. Resolving these questions requires self-consistent hydrodynamic and stellar-evolution calculations based on first-principles dynamics (see \citet{ELCChenLai2026_50} for related work on eccentric stellar binaries). We plan to study the subsequent evolution of stars that reach the rpTDE boundary in a future work. 

Finally, regardless of the treatment of the stellar response to tidal heating, our calculation shows that the rate of short-period (less than a few years) rpTDEs supplied directly by single stars in a nuclear star cluster remains far below the observed rate. The reason is that the narrow semimajor-axis interval required for these events receives too few stars through single-star empty-loss-cone scatterings, and dynamical tides induce only a modest decrease in the orbital period, hence cannot compensate for the rate shortage. 

The shortage of short-period rpTDEs from single stars suggests that other formation channels, such as the Hills mechanism, may be important. In the Hills mechanism, a hard binary enters the SMBH loss cone from a larger distance, and is tidally separated when the center-of-mass pericenter falls within the tidal separation raduis \citep{ELCHills1988_54,ELCSariKobayashiRossi2010_57,ELCCufariCoughlinNixon2022_55}. One component is ejected as a hypervelocity star (HVS), and the other is captured onto a much tighter orbit around the SMBH. The efficiency of this channel depends on the long-term binary orbital evolution before Hills breakup, where the binary may undergo SMBH perturbations, interaction with field stars, and internal interactions between the component stars \citep{ELCBradnickMandelLevin2017_60,ELCHuangLu2026_59,ELCDodiciTremaineWu2026_61}. 

The problem with the Hills mechanism for producing rpTDEs is that, during the binary evolution, the binary components may collide or merge. Formation of short-period rpTDEs through the Hills mechanism is efficient only when the Hills separation takes up a large fraction of the outcomes of the binary evolution. Also, producing the observed short period of rpTDE candidate samples requires very tight, nearly-contact binaries, which may not be stable against binary mass transfer and merger. The tidal separation of such binaries also produces too large HVS speeds, which may be in tension with the observed HVS population \citep{ELCPanLai2026_35}. A complete model of rpTDE formation through the Hills mechanism must therefore track the long-term binary evolution from the NSC to the Hills breakup or binary merger/collision on a population level, followed by the subsequent evolution of the captured star under the influence of tides and scatterings. We plan to study the long-term binary orbital evolution in a future work. 

\section{Conclusions}\label{sec:6}

We have studied the long-term evolution of stars on high-eccentricity orbits around an SMBH under the combined influences of gravitational scatterings (with other stars in a nuclear star cluster) and tidal interaction (with the SMBH). A brute-force approach based on direct $N$-body integration and fluid simulation is impractical, given the long timescale involved, the complexity of dynamical tides and the statistical nature of the scattering process. Instead, we develop an iterative algebraic map that can be efficiently evolved for a wide range of physical parameters and initial conditions. The map couples two-body relaxation (scatterings) near the apocenter to dynamical tides at the pericenter. Scatterings primarily change the star's pericenter distance through angular-momentum diffusion. Tides primarily change its semimajor axis through orbital energy exchange with stellar oscillations. Together, these processes drive the orbital evolution of the star, leading to TDEs, rpTDEs and stellar EMRIs (extreme mass ratio inspirals).

To isolate the effects of scatterings and tides on the orbital evolution, we first consider a model in which we assume tidal dissipation leaves the stellar structure unchanged. This amounts to assuming that the extra heat generated by tides is radiated away efficiently within one orbital period. We find that stars on orbits with initial periods longer than a few hundred years evolve to experience rpTDEs (for an SMBH mass of $\sim 10^6 M_\odot$), whereas those with periods shorter than a few tens of years predominantly become stellar EMRIs (see Figure~\ref{fig:2}). Only a small fraction of the short-period (less than 10 years) systems become rpTDEs (see Figure~\ref{fig:6}) because tidal interactions lead to significant orbital decay and subsequent circularization by gravitational-wave emission. These calculations also show that in many cases, the accumulated tidal heating is a large fraction of the stellar binding energy (see Figures~\ref{fig:3}--\ref{fig:5}), indicating that the treatment of the stellar response to tidal heating is crucial for determining the fate of the star.

We then consider a minimal extension of the model that allows stellar expansion from accumulated tidal heating. We find that the short-period (less than a few tens of years) EMRI-bound systems instead evolve to become rpTDEs because stellar expansion increases the tidal radius and moves the rpTDE boundary outward (Figure~\ref{fig:8}). There is only a small amount of orbital decay before rpTDEs occur.

Importantly, our results suggest that stars associated with rpTDEs likely have experienced significant tidal heating prior to the rpTDE phase, and thus may have structures quite different from those of normal main-sequence stars. This would affect the interpretation of observed rpTDEs such as the luminosities of successive pTDE flares.

Our calculations also show that the short-period (less than a few years) rpTDE rate supplied directly by single stars in a nuclear star cluster remains far below the observed rate even when the effect of dynamical tides is included, regardless of the treatment of the stellar response to tidal heating \citep[see][]{ELCPanLai2026_35}.

Our method (algebraic map) can nevertheless be applied to describe the evolution of the captured star following a binary breakup by the SMBH (the Hills mechanism). This suggests a formation channel of rpTDEs that begins with hard binaries entering the loss cone, followed by long-term binary evolution, Hills breakup, and single-star dynamical evolution driven by tides and scatterings. Such a channel may dominate the supply of observable rpTDEs. We plan to study these issues in a follow-up work.

\appendix
\renewcommand*{\theHequation}{\Alph{section}.\arabic{equation}}

\section{Tidal Energy Transfer at Pericenter}\label{sec:appendix-kick}

Following \citet{ELCVickLai2018_40} and \citet{ELCVickLaiAnderson2019_42}, we compute the energy transfer (from the orbit to the star) on a nearly parabolic passage at $r_p=\eta r_t$:
\begin{equation}
\papermath{\Delta E_{\alpha, 1}=|\Delta c_{\alpha,1}(\eta)|^2\frac{GMm}{2a_0}
=\frac{GM^2R^5}{(\eta r_t)^6}T_2(\eta).}
\label{eq:source-105}
\end{equation}
The dimensionless tidal coupling is $T_2(\eta)=2\pi^2Q_\alpha^2|K_{22}|^2$, where $Q_\alpha$ is the dimensionless tidal overlap and $K_{22}$ is the orbital integral. The latter is
\begin{equation}
\papermath{K_{22}=\frac{W_{22}}{2\pi}\sqrt{\frac{Gm}{R^3}}
\int_{-\infty}^{\infty}\left[\frac{r_p}{r(t)}\right]^3
\mathrm e^{\mathrm i\omega_\alpha t-2\mathrm i\Phi(t)}\,\mathrm dt,}
\label{eq:tidal-orbit-integral}
\end{equation}
where $W_{22}=\sqrt{3\pi/10}$ and $r(t)$ and $\Phi(t)$ are the separation and true anomaly along the encounter, respectively, with pericenter at $t=0$. We evaluate it using the nearly parabolic approximation \citep{ELCLai1997_37,ELCVickLai2018_40}
\begin{equation}
\papermath{\begin{aligned}
K_{22}&\simeq\frac{2}{\sqrt{15}}(\eta z)^{3/2}\mathrm e^{-2z/3}A(z),\\
A(z)&=1-\frac{\sqrt\pi}{4\sqrt z},\qquad
z=\sqrt2\bar\omega_\alpha\eta^{3/2}.
\end{aligned}}
\label{eq:tidal-orbit-asymptotic}
\end{equation}
Where $\bar\omega_\alpha\equiv\omega_\alpha/(Gm/R^3)^{1/2}$. We model the star as a nonrotating $\gamma=5/3$ polytrope and include only the quadrupolar $f$-mode with $\bar\omega_\alpha=1.46$ and $Q_\alpha=0.49$. We neglect tidal angular-momentum transfer and spin feedback in this paper.

We define the stellar binding energy as $E_\mathrm{bind}=-Gm^2/R$ and denote $R_E\equiv|E_\mathrm{bind}/E_{B,0}|$, with $E_{B,0}=-GMm/(2a_0)$. At the first pericenter passage, the dimensionless energy transfer is
\begin{equation}
\papermath{\begin{aligned}
\Delta\tilde E_{\alpha,1}&\equiv|\Delta c_{\alpha,1}|^2
=R_E\eta_0^{-6}T_2(\eta_0)\\
&=\frac{16}{15}\pi^2R_E z_0 Q_\alpha^2\bar\omega_\alpha^2
A(z_0)^2\mathrm e^{-4z_0/3},
\end{aligned}}
\label{eq:source-111}
\end{equation}
where $z_0$ is calculated with $\eta_0$. Using $\eta_k=\eta_0l_k^2$ and $z_k=z_0l_k^3$, where $l_k=J_k/J_0$ and $J_0$ is the initial orbital specific angular momentum, we write the kick of the mode amplitude at any pericenter distance as
\begin{equation}
\papermath{\Delta c_{\alpha,k}(\eta_k)=\Delta c_{\alpha,1}\,l_k^{3/2}
\exp\!\left[\frac{2}{3}(z_0-z_k)\right]\frac{A(z_k)}{A(z_0)}}.
\label{eq:source-135}
\end{equation}

\section{Analytical Theory of Orbital Shrinkage}\label{sec:appendix-a}

In this section, we present an analytical theory of the orbital shrinkage in the rpTDE-dominated region of the $(a, r_p)$ phase space. We treat the phase-dependent tidal energy exchange as approximately equal to its chaotic-tide average \citep{ELCVickLai2018_40,ELCWu2018_41}. 

To follow the shrinkage before disruption, we use the instantaneous binding-energy ratio $X'=|E_B|/|E_{B,0}|=a_0/a$, which starts at unity and becomes the final shrinkage $X=a_0/a_f$ at disruption. The angular-momentum change due to scatterings is coupled to tides through the period-dependence of $\sigma_{l,k}^2$, where $\sigma_{l,k}=\sigma_{J,k}/J_0$ ($J_0$ is the initial orbital specific angular momentum) is the dimensionless form of the scattering step in Eqs.~\eqref{eq:source-189'} and \eqref{eq:source-189}. We use the accumulated variance $V\equiv\sum_{k=1}^{n}\sigma_{l,k}^2$ as a diffusion clock ($n$ is the orbit count). In the continuum approximation, we have
\begin{equation}
\begin{aligned}
\frac{\mathrm{d}V}{\mathrm{d}n}&=R_{J,0}^{-1}X'^{-9/4},\\
\frac{\mathrm{d}X'}{\mathrm{d}n}&=\Delta\tilde E_\alpha(l),
\end{aligned}
\label{eq:source-296}
\end{equation}
where $l=J/J_0$, and $R_{J,0}=R_J(P_0,\eta_0)$. The first relation follows from $\sigma_l^2=R_{J,0}^{-1}(P/P_0)^{3/2}$, and the second describes the tidal energy exchange.

For randomized mode phases, the interference term in $|c_\alpha+\Delta c_\alpha|^2-|c_\alpha|^2$ averages to zero, leaving the mean energy transfer $\Delta\tilde E_\alpha(l)=[\Delta c_\alpha(l)]^2$. Eq.~\eqref{eq:source-135} then gives
\begin{equation}
\Delta\tilde E_\alpha(l)=(\Delta c_{\alpha,1})^2 l^3
\exp\!\left[\frac{4}{3}z_0(1-l^3)\right]\left[\frac{A(z)}{A(z_0)}\right]^2,
\label{eq:mean-kick-shape}
\end{equation}
where $A$ and $z$ are defined in Eq.~\eqref{eq:tidal-orbit-asymptotic}. We normalize this energy transfer to the terminal energy transfer $\Delta\tilde E_{\alpha,\mathrm{lc}}=\Delta \tilde E_{\alpha}(\eta=2)$ at the rpTDE boundary, defining 
\begin{equation}
g(l)\equiv\Delta\tilde E_\alpha(l)/\Delta\tilde E_{\alpha,\mathrm{lc}}, \quad \Lambda_\mathrm{lc}\equiv R_{J,0}\Delta\tilde E_{\alpha,\mathrm{lc}}.
\end{equation}
Eliminating the orbit count from Eq.~\eqref{eq:source-296} gives
\begin{equation}
\frac{\mathrm{d}X'}{\mathrm{d}V}=\Lambda_\mathrm{lc}X'^{9/4}g(l).
\label{eq:shrinkage-diffusion-clock}
\end{equation}
For a path that reaches the rpTDE boundary within a finite $X'$, integration from $X'=1$ to $X$ yields
\begin{equation}
X^{-5/4}=1-\frac{5}{4}\Lambda_\mathrm{lc}I(V_\mathrm{hit}),
\label{eq:source-305}
\end{equation}
where
\begin{equation}
I(V_\mathrm{hit})\equiv\int_0^{V_\mathrm{hit}}g[l(V)]\,\mathrm{d}V,
\end{equation}
and $V_\text{hit}$ represents the accumulated variance when and evolution trajectory hits the rpTDE boundary. Both $V_\mathrm{hit}$ and $I$ depend on the stochastic angular-momentum evolution path. Averaging Eq.~\eqref{eq:source-305} over all paths that end up as rpTDE within the phase-averaged model gives $\langle X^{-5/4}\rangle=1-(5/4)\Lambda_\mathrm{lc}\langle I\rangle$. The corresponding characteristic shrinkage is
\begin{equation}
\begin{aligned}
X_\text{eff}&\equiv\langle X^{-5/4}\rangle^{-4/5}\\
&=\left[1-\frac{5}{4}\Lambda_\mathrm{lc}\langle I\rangle\right]^{-4/5}.
\end{aligned}
\label{eq:source-311}
\end{equation}

To estimate $\langle I\rangle$, we follow 2D Brownian paths in angular momentum space until they first hit the rpTDE boundary. A backward-equation analysis gives the expected action \citep{ELCKac1949_62,ELCksendal2003_B3}:
\begin{equation}
\langle I\rangle=4\int_{l_f}^1\frac{\mathrm{d}r}{r}
\int_r^\infty s g(s)\,\mathrm{d}s.
\label{eq:source-317}
\end{equation}
We present the derivation of this expression in Appendix \ref{appendix:action}.

The breakdown of Eq.~\eqref{eq:source-311} suggests a criterion on the initial orbital period for the transition to EMRI-dominated evolution. As the initial period decreases, the predicted $X_\text{eff}$ grows and diverges when
\begin{equation}
1-\frac{5}{4}\Lambda_\mathrm{lc}\langle I\rangle=0.
\label{eq:source-325}
\end{equation}
This equation gives the criterion for the outcomes to be dominated by EMRIs. For the parameters of our model in Section \ref{sec:3}, this occurs at $P_0\simeq 200$ yrs (see Figure \ref{fig:6}). The breakdown of the analytical theory indicates that the assumption that all evolution cases become rpTDE is no longer valid, and that EMRI outcomes become significant. 

\subsection{Calculation of the Expected Tidal Action}\label{appendix:action}
Here we calculate the expected tidal action for the Brownian process used above. The angular-momentum paths evolve in the accumulated variance $V$ and are absorbed only at the circle $l=l_f$ in 2D angular momentum space, which corresponds to the rpTDE boundary. For a starting radius $l>l_f$, define
\begin{equation}
u(l)\equiv\left\langle\int_0^{V_\mathrm{hit}}
g[l(V)]\,\mathrm{d}V\right\rangle_{l(0)=l},
\label{eq:source-431}
\end{equation}
where $V_\mathrm{hit}$ is the first value of $V$ at which the path reaches the boundary. The initial normalization in the main text is $l(0)=1$, so $\langle I\rangle=u(1)$.

The infinitesimal generator $\mathcal L$ describes the rate of change of an expectation with the diffusion clock \citep{ELCksendal2003_B3}. For a smooth radial function $f(l)$, it is defined by
\begin{equation}
\mathcal L f(l):=\lim_{\Delta V\to0}
\frac{\big\langle f[l(V+\Delta V)]\big\rangle_{l(V)=l}-f(l)}{\Delta V}.
\label{eq:source-437}
\end{equation}
Over a small variance increment, the angular momentum changes according to
\begin{equation}
V\to V+\Delta V,\qquad
\boldsymbol l\to\boldsymbol l+\frac{1}{\sqrt2}
\begin{bmatrix}
\Delta l_x\\
\Delta l_y
\end{bmatrix},
\label{eq:source-443}
\end{equation}
with $\langle\Delta l_x\rangle=\langle\Delta l_y\rangle=0$, $\langle\Delta l_x\Delta l_y\rangle=0$, and $\langle\Delta l_x^2\rangle=\langle\Delta l_y^2\rangle=\Delta V$. Each physical component increment therefore has variance $\Delta V/2$. A Taylor expansion gives
\begin{equation}
\begin{aligned}
\langle\Delta f\rangle
&=\frac{1}{2}f_{xx}\left\langle\frac{\Delta l_x^2}{2}\right\rangle
+\frac{1}{2}f_{yy}\left\langle\frac{\Delta l_y^2}{2}\right\rangle
+o(\Delta V)\\
&=\frac{1}{4}(f_{xx}+f_{yy})\Delta V+o(\Delta V),
\end{aligned}
\label{eq:source-453}
\end{equation}
where $\Delta f=f[l(V+\Delta V)]-f[l(V)]$ and the expectation is conditioned on the current radius $l$. Thus $\mathcal L=\nabla^2/4$ in 2D angular momentum space. 

For $l>l_f$, the expected remaining action is the sum of the contribution during the next small step and the expected action thereafter. Shifting the integration lower limit in Eq.~\eqref{eq:source-431} by $\Delta V$ gives
\begin{equation}
\begin{aligned}
u(l)&=g(l)\Delta V
+\left\langle u[l(\Delta V)]\right\rangle_{l(0)=l}+o(\Delta V)\\
&=g(l)\Delta V+u(l)+\mathcal L u(l)\Delta V+o(\Delta V).
\end{aligned}
\label{eq:source-469}
\end{equation}
Subtracting $u(l)$, dividing by $\Delta V$, and taking the small-step limit yields the backward Poisson equation
\begin{equation}
\mathcal L u=-g,\qquad
u''(l)+\frac{u'(l)}{l}=-4g(l).
\label{eq:source-463}
\end{equation}
This is the backward equation for an expected additive functional of the diffusion, or the additive-functional form of the Feynman--Kac relation \citep{ELCKac1949_62,ELCksendal2003_B3}.

At the absorbing boundary, $u(l_f)=0$ because no further action accumulates. The outer condition $\lim_{l\to\infty}lu'(l)=0$ selects the bounded solution for the rapidly decaying kick profile $g(l)$ and excludes a logarithmic homogeneous term. Conducting double integration of the equation gives the solution:
\begin{equation}
u(l)=4\int_{l_f}^l\frac{\mathrm{d}r}{r}
\int_r^\infty s g(s)\,\mathrm{d}s.
\label{eq:source-478}
\end{equation}
Setting $l=1$ recovers Eq.~\eqref{eq:source-317}. 

\bibliographystyle{aasjournalv7}
\bibliography{ref}

@article{ELCHills1975_1,
  title = {{Possible power source of Seyfert galaxies and QSOs}},
  volume = {254},
  url = {http://dx.doi.org/10.1038/254295a0},
  doi = {10.1038/254295a0},
  number = {5498},
  journal = {\nat},
  publisher = {Springer Science and Business Media LLC},
  author = {Hills, J. G.},
  year = {1975},
  month = {Mar},
  pages = {295--298},
}

@article{ELCRees1988_2,
  title = {{Tidal disruption of stars by black holes of $10^{6}$--$10^{8}$ solar masses in nearby galaxies}},
  volume = {333},
  url = {http://dx.doi.org/10.1038/333523a0},
  doi = {10.1038/333523a0},
  number = {6173},
  journal = {\nat},
  publisher = {Springer Science and Business Media LLC},
  author = {Rees, Martin J.},
  year = {1988},
  month = {June},
  pages = {523--528},
}

@article{ELCGezari2021_3,
  title = {{Tidal Disruption Events}},
  volume = {59},
  url = {http://dx.doi.org/10.1146/annurev-astro-111720-030029},
  doi = {10.1146/annurev-astro-111720-030029},
  number = {1},
  journal = {\araa},
  publisher = {Annual Reviews},
  author = {Gezari, Suvi},
  year = {2021},
  month = {Sept},
  pages = {21--58},
}

@article{ELCStone2020_4,
  title = {{Rates of Stellar Tidal Disruption}},
  volume = {216},
  url = {http://dx.doi.org/10.1007/s11214-020-00651-4},
  doi = {10.1007/s11214-020-00651-4},
  number = {3},
  journal = {\ssr},
  publisher = {Springer Science and Business Media LLC},
  author = {Stone, N. C. and Vasiliev, E. and Kesden, M. and Rossi, E. M. and Perets, H. B. and Amaro-Seoane, P.},
  year = {2020},
  month = {Mar},
  pages = {35},
}

@article{ELCRossi2021_5,
  title = {{The Process of Stellar Tidal Disruption by Supermassive Black Holes: The First Pericenter Passage}},
  volume = {217},
  url = {http://dx.doi.org/10.1007/s11214-021-00818-7},
  doi = {10.1007/s11214-021-00818-7},
  number = {3},
  journal = {\ssr},
  publisher = {Springer Science and Business Media LLC},
  author = {Rossi, E. M. and Stone, N. C. and Law-Smith, J. A. P. and Macleod, M. and Lodato, G. and Dai, J. L. and Mandel, I.},
  year = {2021},
  month = {Mar},
  pages = {40},
}

@article{ELCBonnerotStone2021_6,
  title = {{Formation of an Accretion Flow}},
  volume = {217},
  url = {http://dx.doi.org/10.1007/s11214-020-00789-1},
  doi = {10.1007/s11214-020-00789-1},
  number = {1},
  journal = {\ssr},
  publisher = {Springer Science and Business Media LLC},
  author = {Bonnerot, C. and Stone, N. C.},
  year = {2021},
  month = {Jan},
  pages = {16},
}

@article{ELCPayne2021_7,
  title = {{ASASSN-14ko is a Periodic Nuclear Transient in ESO 253-G003}},
  volume = {910},
  url = {http://dx.doi.org/10.3847/1538-4357/abe38d},
  doi = {10.3847/1538-4357/abe38d},
  number = {2},
  journal = {\apj},
  publisher = {American Astronomical Society},
  author = {Payne, Anna V. and Shappee, Benjamin J. and Hinkle, Jason T. and Vallely, Patrick J. and Kochanek, Christopher S. and Holoien, Thomas W.-S. and Auchettl, Katie and Stanek, K. Z. and Thompson, Todd A. and Neustadt, Jack M. M. and Tucker, Michael A. and Armstrong, James D. and Brimacombe, Joseph and Cacella, Paulo and Cornect, Robert and Denneau, Larry and Fausnaugh, Michael M. and Flewelling, Heather and Grupe, Dirk and Heinze, A. N. and Lopez, Laura A. and Monard, Berto and Prieto, Jose L. and Schneider, Adam C. and Sheppard, Scott S. and Tonry, John L. and Weiland, Henry},
  year = {2021},
  month = {Apr},
  pages = {125},
}

@article{ELCWevers2023_8,
  title = {{Live to Die Another Day: The Rebrightening of AT 2018fyk as a Repeating Partial Tidal Disruption Event}},
  volume = {942},
  url = {http://dx.doi.org/10.3847/2041-8213/ac9f36},
  doi = {10.3847/2041-8213/ac9f36},
  number = {2},
  journal = {\apjl},
  publisher = {American Astronomical Society},
  author = {Wevers, T. and Coughlin, E. R. and Pasham, D. R. and Guolo, M. and Sun, Y. and Wen, S. and Jonker, P. G. and Zabludoff, A. and Malyali, A. and Arcodia, R. and Liu, Z. and Merloni, A. and Rau, A. and Grotova, I. and Short, P. and Cao, Z.},
  year = {2023},
  month = {Jan},
  pages = {L33},
}

@article{ELCPasham2024_9,
  title = {{A Potential Second Shutoff from AT2018fyk: An Updated Orbital Ephemeris of the Surviving Star under the Repeating Partial Tidal Disruption Event Paradigm}},
  volume = {971},
  url = {http://dx.doi.org/10.3847/2041-8213/ad57b3},
  doi = {10.3847/2041-8213/ad57b3},
  number = {2},
  journal = {\apjl},
  publisher = {American Astronomical Society},
  author = {Pasham, Dheeraj and Coughlin, E. R. and Guolo, M. and Wevers, T. and Nixon, C. J. and Hinkle, Jason T. and Bandopadhyay, A.},
  year = {2024},
  month = {Aug},
  pages = {L31},
}

@article{ELCZLiu2023_10,
  title = {{Deciphering the extreme X-ray variability of the nuclear transient eRASSt J045650.3−203750: A likely repeating partial tidal disruption event}},
  volume = {669},
  url = {http://dx.doi.org/10.1051/0004-6361/202244805},
  doi = {10.1051/0004-6361/202244805},
  journal = {\aap},
  publisher = {EDP Sciences},
  author = {Liu, Z. and Malyali, A. and Krumpe, M. and Homan, D. and Goodwin, A. J. and Grotova, I. and Kawka, A. and Rau, A. and Merloni, A. and Anderson, G. E. and Miller-Jones, J. C. A. and Markowitz, A. G. and Ciroi, S. and Di Mille, F. and Schramm, M. and Tang, S. and Buckley, D. A. H. and Gromadzki, M. and Jin, C. and Buchner, J.},
  year = {2023},
  month = {Jan},
  pages = {A75},
}

@article{ELCZLiu2024_11,
  title = {{Rapid evolution of the recurrence time in the repeating partial tidal disruption event eRASSt J045650.3−203750}},
  volume = {683},
  url = {http://dx.doi.org/10.1051/0004-6361/202348682},
  doi = {10.1051/0004-6361/202348682},
  journal = {\aap},
  publisher = {EDP Sciences},
  author = {Liu, Zhu and Ryu, Taeho and Goodwin, A. J. and Rau, A. and Homan, D. and Krumpe, M. and Merloni, A. and Grotova, I. and Anderson, G. E. and Malyali, A. and Miller-Jones, J. C. A.},
  year = {2024},
  month = {Mar},
  pages = {L13},
}

@article{ELCSomalwar2025_12,
  title = {{The First Systematically Identified Repeating Partial Tidal Disruption Event}},
  volume = {985},
  url = {http://dx.doi.org/10.3847/1538-4357/adcc19},
  doi = {10.3847/1538-4357/adcc19},
  number = {2},
  journal = {\apj},
  publisher = {American Astronomical Society},
  author = {Somalwar, Jean J. and Ravi, Vikram and Yao, Yuhan and Guolo, Muryel and Graham, Matthew and Hammerstein, Erica and Lu, Wenbin and Nicholl, Matt and Sharma, Yashvi and Stein, Robert and van Velzen, Sjoert and Bellm, Eric C. and Coughlin, Michael W. and Groom, Steven L. and Masci, Frank J. and Riddle, Reed},
  year = {2025},
  month = {May},
  pages = {175},
}

@article{ELCLin2024_13,
  title = {{The Unluckiest Star: A Spectroscopically Confirmed Repeated Partial Tidal Disruption Event AT 2022dbl}},
  volume = {971},
  url = {http://dx.doi.org/10.3847/2041-8213/ad638e},
  doi = {10.3847/2041-8213/ad638e},
  number = {1},
  journal = {\apjl},
  publisher = {American Astronomical Society},
  author = {Lin, Zheyu and Jiang, Ning and Wang, Tinggui and Kong, Xu and Li, Dongyue and He, Han and Wang, Yibo and Zhu, Jiazheng and Li, Wentao and Jiang, Ji-an and Singh, Avinash and Teja, Rishabh Singh and Sahu, D. K. and Jin, Chichuan and Maeda, Keiichi and Huang, Shifeng},
  year = {2024},
  month = {Aug},
  pages = {L26},
}

@article{ELCHinkle2026_14,
  doi = {10.48550/ARXIV.2606.06578},
  url = {https://arxiv.org/abs/2606.06578},
  author = {Hinkle, Jason T. and Liu, Chang and Miller, Adam A. and Chen, Ping and Auchettl, Katie and Shappee, Benjamin J. and Kochanek, Christopher S. and Stanek, K. Z. and Thompson, Todd A.},
  title = {{A Disappearing Act: Constraints From "Missing" Flares of Repeating Partial TDE Candidates}},
  publisher = {arXiv},
  year = {2026},
  journal = {arXiv e-prints},
  archivePrefix = {arXiv},
  eprint = {2606.06578},
}

@article{ELCYujunYao2026_15,
  title = {{Rate of repeating tidal disruption events with a 5–19 years interval}},
  volume = {709},
  url = {http://dx.doi.org/10.1051/0004-6361/202659126},
  doi = {10.1051/0004-6361/202659126},
  journal = {\aap},
  publisher = {EDP Sciences},
  author = {Yao, Yujun and Sun, Luming and Wu, Tao and Zhong, Shiyan and Jiang, Ning and Shu, Xinwen},
  year = {2026},
  month = {May},
  pages = {A209},
}

@article{ELCGuillochonRamirezRuiz2013_16,
  title = {{HYDRODYNAMICAL SIMULATIONS TO DETERMINE THE FEEDING RATE OF BLACK HOLES BY THE TIDAL DISRUPTION OF STARS: THE IMPORTANCE OF THE IMPACT PARAMETER AND STELLAR STRUCTURE}},
  volume = {767},
  url = {http://dx.doi.org/10.1088/0004-637X/767/1/25},
  doi = {10.1088/0004-637x/767/1/25},
  number = {1},
  journal = {\apj},
  publisher = {American Astronomical Society},
  author = {Guillochon, James and Ramirez-Ruiz, Enrico},
  year = {2013},
  month = {Mar},
  pages = {25},
}

@article{ELCRyu2020_17,
  title = {{Tidal Disruptions of Main-sequence Stars. I. Observable Quantities and Their Dependence on Stellar and Black Hole Mass}},
  volume = {904},
  url = {http://dx.doi.org/10.3847/1538-4357/abb3cf},
  doi = {10.3847/1538-4357/abb3cf},
  number = {2},
  journal = {\apj},
  publisher = {American Astronomical Society},
  author = {Ryu, Taeho and Krolik, Julian and Piran, Tsvi and Noble, Scott C.},
  year = {2020},
  month = {Nov},
  pages = {98},
}

@article{ELCCLiu2023_18,
  title = {{Tidal Disruption Events from Eccentric Orbits and Lessons Learned from the Noteworthy ASASSN-14ko}},
  volume = {944},
  url = {http://dx.doi.org/10.3847/1538-4357/acafe1},
  doi = {10.3847/1538-4357/acafe1},
  number = {2},
  journal = {\apj},
  publisher = {American Astronomical Society},
  author = {Liu, Chang and Mockler, Brenna and Ramirez-Ruiz, Enrico and Yarza, Ricardo and Law-Smith, Jamie A. P. and Naoz, Smadar and Melchor, Denyz and Rose, Sanaea},
  year = {2023},
  month = {Feb},
  pages = {184},
}

@article{ELCCLiuYarzaRamirezRuiz2025_19,
  title = {{Repeating Partial Tidal Encounters of Sun-like Stars Leading to Their Complete Disruption}},
  volume = {979},
  url = {http://dx.doi.org/10.3847/1538-4357/ad9b0b},
  doi = {10.3847/1538-4357/ad9b0b},
  number = {1},
  journal = {\apj},
  publisher = {American Astronomical Society},
  author = {Liu, Chang and Yarza, Ricardo and Ramirez-Ruiz, Enrico},
  year = {2025},
  month = {Jan},
  pages = {40},
}

@article{ELCBandopadhyay2024_20,
  title = {{Repeating Nuclear Transients from Repeating Partial Tidal Disruption Events: Reproducing ASASSN-14ko and AT2020vdq}},
  volume = {974},
  url = {http://dx.doi.org/10.3847/1538-4357/ad6a5a},
  doi = {10.3847/1538-4357/ad6a5a},
  number = {1},
  journal = {\apj},
  publisher = {American Astronomical Society},
  author = {Bandopadhyay, Ananya and Coughlin, Eric R. and Nixon, C. J. and Pasham, Dheeraj R.},
  year = {2024},
  month = {Oct},
  pages = {80},
}

@article{ELCBandopadhyayCoughlinNixon2025_21,
  title = {{Repeated Tidal Interactions Between Stars and Supermassive Black Holes: Mass Transfer, Stability, and Implications for Repeating Partial Tidal Disruption Events}},
  volume = {987},
  url = {http://dx.doi.org/10.3847/1538-4357/add9a5},
  doi = {10.3847/1538-4357/add9a5},
  number = {1},
  journal = {\apj},
  publisher = {American Astronomical Society},
  author = {Bandopadhyay, Ananya and Coughlin, Eric R. and Nixon, C. J.},
  year = {2025},
  month = {June},
  pages = {16},
}

@article{ELCMacLeod2013_23,
  title = {{SPOON-FEEDING GIANT STARS TO SUPERMASSIVE BLACK HOLES: EPISODIC MASS TRANSFER FROM EVOLVING STARS AND THEIR CONTRIBUTION TO THE QUIESCENT ACTIVITY OF GALACTIC NUCLEI}},
  volume = {777},
  url = {http://dx.doi.org/10.1088/0004-637X/777/2/133},
  doi = {10.1088/0004-637x/777/2/133},
  number = {2},
  journal = {\apj},
  publisher = {American Astronomical Society},
  author = {MacLeod, Morgan and Ramirez-Ruiz, Enrico and Grady, Sean and Guillochon, James},
  year = {2013},
  month = {Oct},
  pages = {133},
}

@article{ELCFrankRees1976_24,
  title = {{Effects of Massive Central Black Holes on Dense Stellar Systems}},
  volume = {176},
  url = {http://dx.doi.org/10.1093/mnras/176.3.633},
  doi = {10.1093/mnras/176.3.633},
  number = {3},
  journal = {\mnras},
  publisher = {Oxford University Press (OUP)},
  author = {Frank, J. and Rees, M. J.},
  year = {1976},
  month = {Sept},
  pages = {633--647},
}

@article{ELCLightmanShapiro1977_25,
  title = {{The distribution and consumption rate of stars around a massive, collapsed object}},
  volume = {211},
  url = {http://dx.doi.org/10.1086/154925},
  doi = {10.1086/154925},
  journal = {\apj},
  publisher = {American Astronomical Society},
  author = {Lightman, A. P. and Shapiro, S. L.},
  year = {1977},
  month = {Jan},
  pages = {244},
}

@article{ELCCohnKulsrud1978_26,
  title = {{The stellar distribution around a black hole - Numerical integration of the Fokker-Planck equation}},
  volume = {226},
  url = {http://dx.doi.org/10.1086/156685},
  doi = {10.1086/156685},
  journal = {\apj},
  publisher = {American Astronomical Society},
  author = {Cohn, H. and Kulsrud, R. M.},
  year = {1978},
  month = {Dec},
  pages = {1087},
}

@article{ELCBahcallWolf1976_27,
  title = {{Star distribution around a massive black hole in a globular cluster}},
  volume = {209},
  url = {http://dx.doi.org/10.1086/154711},
  doi = {10.1086/154711},
  journal = {\apj},
  publisher = {American Astronomical Society},
  author = {Bahcall, J. N. and Wolf, R. A.},
  year = {1976},
  month = {Oct},
  pages = {214},
}

@article{ELCTremaine2002_28,
  title = {{The Slope of the Black Hole Mass versus Velocity Dispersion Correlation}},
  volume = {574},
  url = {http://dx.doi.org/10.1086/341002},
  doi = {10.1086/341002},
  number = {2},
  journal = {\apj},
  publisher = {American Astronomical Society},
  author = {Tremaine, Scott and Gebhardt, Karl and Bender, Ralf and Bower, Gary and Dressler, Alan and Faber, S. M. and Filippenko, Alexei V. and Green, Richard and Grillmair, Carl and Ho, Luis C. and Kormendy, John and Lauer, Tod R. and Magorrian, John and Pinkney, Jason and Richstone, Douglas},
  year = {2002},
  month = {Aug},
  pages = {740--753},
}

@article{ELCMagorrianTremaine1999_29,
  title = {{Rates of tidal disruption of stars by massive central black holes}},
  volume = {309},
  url = {http://dx.doi.org/10.1046/j.1365-8711.1999.02853.x},
  doi = {10.1046/j.1365-8711.1999.02853.x},
  number = {2},
  journal = {\mnras},
  publisher = {Oxford University Press (OUP)},
  author = {Magorrian, J. and Tremaine, S.},
  year = {1999},
  month = {Oct},
  pages = {447--460},
}

@article{ELCMerritt2013_30,
  title = {{Loss-cone dynamics}},
  volume = {30},
  url = {http://dx.doi.org/10.1088/0264-9381/30/24/244005},
  doi = {10.1088/0264-9381/30/24/244005},
  number = {24},
  journal = {Classical and Quantum Gravity},
  publisher = {IOP Publishing},
  author = {Merritt, David},
  year = {2013},
  month = {Nov},
  pages = {244005},
}

@article{ELCPeters1964_31,
  title = {{Gravitational Radiation and the Motion of Two Point Masses}},
  volume = {136},
  url = {http://dx.doi.org/10.1103/PhysRev.136.B1224},
  doi = {10.1103/physrev.136.b1224},
  number = {4B},
  journal = {Physical Review},
  publisher = {American Physical Society (APS)},
  author = {Peters, P. C.},
  year = {1964},
  month = {Nov},
  pages = {B1224--B1232},
}

@article{ELCHopmanAlexander2005_32,
  title = {{The Orbital Statistics of Stellar Inspiral and Relaxation near a Massive Black Hole: Characterizing Gravitational Wave Sources}},
  volume = {629},
  url = {http://dx.doi.org/10.1086/431475},
  doi = {10.1086/431475},
  number = {1},
  journal = {\apj},
  publisher = {American Astronomical Society},
  author = {Hopman, Clovis and Alexander, Tal},
  year = {2005},
  month = {Aug},
  pages = {362--372},
}

@article{ELCSariFragione2019_33,
  title = {{Tidal Disruption Events, Main-sequence Extreme-mass Ratio Inspirals, and Binary Star Disruptions in Galactic Nuclei}},
  volume = {885},
  url = {http://dx.doi.org/10.3847/1538-4357/ab43df},
  doi = {10.3847/1538-4357/ab43df},
  number = {1},
  journal = {\apj},
  publisher = {American Astronomical Society},
  author = {Sari, Re'em and Fragione, Giacomo},
  year = {2019},
  month = {Oct},
  pages = {24},
}

@article{ELCBroggi2024_34,
  title = {{Repeating partial disruptions and two-body relaxation}},
  volume = {7},
  url = {http://dx.doi.org/10.33232/001c.120086},
  doi = {10.33232/001c.120086},
  journal = {The Open Journal of Astrophysics},
  publisher = {Maynooth University},
  author = {Broggi, Luca and Stone, Nicholas C. and Ryu, Taeho and Bortolas, Elisa and Dotti, Massimo and Bonetti, Matteo and Sesana, Alberto},
  year = {2024},
  month = {June},
}

@article{ELCPanLai2026_35,
  title = {{A Formation Crisis of Repeating Partial Tidal Disruption Events}},
  volume = {1002},
  url = {http://dx.doi.org/10.3847/2041-8213/ae5d44},
  doi = {10.3847/2041-8213/ae5d44},
  number = {1},
  journal = {\apjl},
  publisher = {American Astronomical Society},
  author = {Pan, Zhen and Lai, Dong},
  year = {2026},
  month = {Apr},
  pages = {L14},
}

@article{ELCPressTeukolsky1977_36,
  title = {{On formation of close binaries by two-body tidal capture}},
  volume = {213},
  url = {http://dx.doi.org/10.1086/155143},
  doi = {10.1086/155143},
  journal = {\apj},
  publisher = {American Astronomical Society},
  author = {Press, W. H. and Teukolsky, S. A.},
  year = {1977},
  month = {Apr},
  pages = {183},
}

@article{ELCLai1997_37,
  title = {{Dynamical Tides in Rotating Binary Stars}},
  volume = {490},
  url = {http://dx.doi.org/10.1086/304899},
  doi = {10.1086/304899},
  number = {2},
  journal = {\apj},
  publisher = {American Astronomical Society},
  author = {Lai, Dong},
  year = {1997},
  month = {Dec},
  pages = {847--862},
}

@article{ELCVickLai2018_40,
  title = {{Dynamical tides in highly eccentric binaries: chaos, dissipation, and quasi-steady state}},
  volume = {476},
  url = {http://dx.doi.org/10.1093/mnras/sty225},
  doi = {10.1093/mnras/sty225},
  number = {1},
  journal = {\mnras},
  publisher = {Oxford University Press (OUP)},
  author = {Vick, Michelle and Lai, Dong},
  year = {2018},
  month = {Jan},
  pages = {482--495},
}

@article{ELCWu2018_41,
  title = {{Diffusive Tidal Evolution for Migrating Hot Jupiters}},
  volume = {155},
  url = {http://dx.doi.org/10.3847/1538-3881/aaa970},
  doi = {10.3847/1538-3881/aaa970},
  number = {3},
  journal = {\aj},
  publisher = {American Astronomical Society},
  author = {Wu, Yanqin},
  year = {2018},
  month = {Feb},
  pages = {118},
}

@article{ELCVickLaiAnderson2019_42,
  title = {{Chaotic Tides in Migrating Gas Giants: Forming Hot and Transient Warm Jupiters via Lidov-Kozai Migration}},
  url = {http://dx.doi.org/10.1093/mnras/stz354},
  doi = {10.1093/mnras/stz354},
  journal = {\mnras},
  publisher = {Oxford University Press (OUP)},
  author = {Vick, Michelle and Lai, Dong and Anderson, Kassandra R},
  year = {2019},
  month = {Feb},
  volume = {484},
  number = {4},
  pages = {5645--5668},
}

@article{ELCWeinberg2012_43,
  title = {{NONLINEAR TIDES IN CLOSE BINARY SYSTEMS}},
  volume = {751},
  url = {http://dx.doi.org/10.1088/0004-637X/751/2/136},
  doi = {10.1088/0004-637x/751/2/136},
  number = {2},
  journal = {\apj},
  publisher = {American Astronomical Society},
  author = {Weinberg, Nevin N. and Arras, Phil and Quataert, Eliot and Burkart, Josh},
  year = {2012},
  month = {May},
  pages = {136},
}

@article{ELCMacLeodVickLoeb2022_44,
  title = {{Tidal Wave Breaking in the Eccentric Lead-in to Mass Transfer and Common Envelope Phases}},
  volume = {937},
  url = {http://dx.doi.org/10.3847/1538-4357/ac8aff},
  doi = {10.3847/1538-4357/ac8aff},
  number = {1},
  journal = {\apj},
  publisher = {American Astronomical Society},
  author = {MacLeod, Morgan and Vick, Michelle and Loeb, Abraham},
  year = {2022},
  month = {Sept},
  pages = {37},
}

@article{ELCLiLoeb2013_45,
  title = {{Accumulated tidal heating of stars over multiple pericentre passages near SgrA*}},
  volume = {429},
  url = {http://dx.doi.org/10.1093/mnras/sts567},
  doi = {10.1093/mnras/sts567},
  number = {4},
  journal = {\mnras},
  publisher = {Oxford University Press (OUP)},
  author = {Li, Gongjie and Loeb, Abraham},
  year = {2013},
  month = {Jan},
  pages = {3040--3046},
}

@article{ELCAlexanderMorris2003_46,
  title = {{Squeezars: Tidally Powered Stars Orbiting a Massive Black Hole}},
  volume = {590},
  url = {http://dx.doi.org/10.1086/376671},
  doi = {10.1086/376671},
  number = {1},
  journal = {\apj},
  publisher = {American Astronomical Society},
  author = {Alexander, Tal and Morris, Mark},
  year = {2003},
  month = {May},
  pages = {L25--L28},
}

@article{ELCPZYaoQuataert2026_47,
  title = {{Mass Transfer in Tidally Heated Stars Orbiting Massive Black Holes and Implications for Repeating Nuclear Transients}},
  volume = {9},
  url = {http://dx.doi.org/10.33232/001c.164077},
  doi = {10.33232/001c.164077},
  journal = {The Open Journal of Astrophysics},
  publisher = {Maynooth University},
  author = {Yao, Philippe Z. and Quataert, Eliot},
  year = {2026},
  month = {June},
}

@article{ELCLauMcKeeverYu2026_48,
  title = {{Irregular Repeating Tidal Disruption Events Due to Diffusive Tides}},
  volume = {1003},
  url = {http://dx.doi.org/10.3847/2041-8213/ae6b68},
  doi = {10.3847/2041-8213/ae6b68},
  number = {2},
  journal = {\apjl},
  publisher = {American Astronomical Society},
  author = {Lau, Shu Yan and McKeever, Ethan and Yu, Hang},
  year = {2026},
  month = {May},
  pages = {L36},
}

@article{ELCLinialQuataert2024_49,
  title = {{Tidal Disruption of a Star on a Nearly Circular Orbit}},
  volume = {974},
  url = {http://dx.doi.org/10.3847/1538-4357/ad67cf},
  doi = {10.3847/1538-4357/ad67cf},
  number = {1},
  journal = {\apj},
  publisher = {American Astronomical Society},
  author = {Linial, Itai and Quataert, Eliot},
  year = {2024},
  month = {Oct},
  pages = {67},
}

@article{ELCChenLai2026_50,
  doi = {10.48550/ARXIV.2606.04966},
  url = {https://arxiv.org/abs/2606.04966},
  author = {Chen, Tian-Shun and Lai, Dong},
  title = {{Bridging Roche Lobe Overflow and micro-TDEs: The Runaway Evolution of Eccentric Mass Transfer in Star-Black Hole Binaries}},
  publisher = {arXiv},
  year = {2026},
  journal = {arXiv e-prints},
  archivePrefix = {arXiv},
  eprint = {2606.04966},
}

@article{ELCRauchTremaine1996_51,
  title = {{Resonant relaxation in stellar systems}},
  volume = {1},
  url = {http://dx.doi.org/10.1016/S1384-1076(96)00012-7},
  doi = {10.1016/s1384-1076(96)00012-7},
  number = {2},
  journal = {New Astronomy},
  publisher = {Elsevier BV},
  author = {Rauch, Kevin P. and Tremaine, Scott},
  year = {1996},
  month = {Oct},
  pages = {149--170},
}

@article{ELCHopmanAlexander2006_52,
  title = {{Resonant Relaxation near a Massive Black Hole: The Stellar Distribution and Gravitational Wave Sources}},
  volume = {645},
  url = {http://dx.doi.org/10.1086/504400},
  doi = {10.1086/504400},
  number = {2},
  journal = {\apj},
  publisher = {American Astronomical Society},
  author = {Hopman, Clovis and Alexander, Tal},
  year = {2006},
  month = {July},
  pages = {1152--1163},
}

@article{ELCHills1988_54,
  title = {{Hyper-velocity and tidal stars from binaries disrupted by a massive Galactic black hole}},
  volume = {331},
  url = {http://dx.doi.org/10.1038/331687a0},
  doi = {10.1038/331687a0},
  number = {6158},
  journal = {\nat},
  publisher = {Springer Science and Business Media LLC},
  author = {Hills, J. G.},
  year = {1988},
  month = {Feb},
  pages = {687--689},
}

@article{ELCCufariCoughlinNixon2022_55,
  title = {{Using the Hills Mechanism to Generate Repeating Partial Tidal Disruption Events and ASASSN-14ko}},
  volume = {929},
  url = {http://dx.doi.org/10.3847/2041-8213/ac6021},
  doi = {10.3847/2041-8213/ac6021},
  number = {2},
  journal = {\apjl},
  publisher = {American Astronomical Society},
  author = {Cufari, M. and Coughlin, Eric R. and Nixon, C. J.},
  year = {2022},
  month = {Apr},
  pages = {L20},
}

@article{ELCCufariNixonCoughlin2023_56,
  title = {{Tidal capture of stars by supermassive black holes: implications for periodic nuclear transients and quasi-periodic eruptions}},
  volume = {520},
  url = {http://dx.doi.org/10.1093/mnrasl/slad001},
  doi = {10.1093/mnrasl/slad001},
  number = {1},
  journal = {\mnras},
  publisher = {Oxford University Press (OUP)},
  author = {Cufari, M and Nixon, C J and Coughlin, Eric R},
  year = {2023},
  month = {mar},
  pages = {L38--L41},
}

@article{ELCSariKobayashiRossi2010_57,
  title = {{HYPERVELOCITY STARS AND THE RESTRICTED PARABOLIC THREE-BODY PROBLEM}},
  volume = {708},
  url = {http://dx.doi.org/10.1088/0004-637X/708/1/605},
  doi = {10.1088/0004-637x/708/1/605},
  number = {1},
  journal = {\apj},
  publisher = {American Astronomical Society},
  author = {Sari, Re'em and Kobayashi, Shiho and Rossi, Elena M.},
  year = {2010},
  month = {jan},
  pages = {605--614},
}

@article{ELCHuangLu2026_59,
  title = {{Formation of Close Binaries through Massive Black Hole Perturbations and Chaotic Tides}},
  volume = {9},
  url = {http://dx.doi.org/10.33232/001c.161765},
  doi = {10.33232/001c.161765},
  journal = {The Open Journal of Astrophysics},
  publisher = {Maynooth University},
  author = {Huang, Howard Hao-Tse and Lu, Wenbin},
  year = {2026},
  month = {May},
}

@article{ELCBradnickMandelLevin2017_60,
  title = {{Stellar binaries in galactic nuclei: tidally stimulated mergers followed by tidal disruptions}},
  volume = {469},
  url = {http://dx.doi.org/10.1093/mnras/stx1007},
  doi = {10.1093/mnras/stx1007},
  number = {2},
  journal = {\mnras},
  publisher = {Oxford University Press (OUP)},
  author = {Bradnick, B. and Mandel, I. and Levin, Y.},
  year = {2017},
  month = {Apr},
  pages = {2042--2048},
}

@article{ELCDodiciTremaineWu2026_61,
  title = {{Dynamical Evolution of Stellar Binaries in Galactic Centers}},
  volume = {1000},
  url = {http://dx.doi.org/10.3847/1538-4357/ae48ef},
  doi = {10.3847/1538-4357/ae48ef},
  number = {2},
  journal = {\apj},
  publisher = {American Astronomical Society},
  author = {Dodici, Mark and Tremaine, Scott and Wu, Yanqin},
  year = {2026},
  month = {Mar},
  pages = {226},
}

@article{ELCKac1949_62,
  title = {{On distributions of certain Wiener functionals}},
  volume = {65},
  url = {http://dx.doi.org/10.1090/S0002-9947-1949-0027960-X},
  doi = {10.1090/s0002-9947-1949-0027960-x},
  number = {1},
  journal = {Transactions of the American Mathematical Society},
  publisher = {American Mathematical Society (AMS)},
  author = {Kac, M.},
  year = {1949},
  pages = {1--13},
}

@article{ELCEfron1979_63,
  title = {{Bootstrap Methods: Another Look at the Jackknife}},
  volume = {7},
  url = {http://dx.doi.org/10.1214/aos/1176344552},
  doi = {10.1214/aos/1176344552},
  number = {1},
  journal = {The Annals of Statistics},
  publisher = {Institute of Mathematical Statistics},
  author = {Efron, B.},
  year = {1979},
  month = {Jan},
  pages = {1--26},
}

@article{ELCKDAlexander2020_65,
  title = {{Radio Properties of Tidal Disruption Events}},
  volume = {216},
  url = {http://dx.doi.org/10.1007/s11214-020-00702-w},
  doi = {10.1007/s11214-020-00702-w},
  number = {5},
  journal = {\ssr},
  publisher = {Springer Science and Business Media LLC},
  author = {Alexander, Kate D. and van Velzen, Sjoert and Horesh, Assaf and Zauderer, B. Ashley},
  year = {2020},
  month = {June},
  pages = {81},
}

@article{ELCStoneMetzger2016_66,
  title = {{Rates of stellar tidal disruption as probes of the supermassive black hole mass function}},
  volume = {455},
  url = {http://dx.doi.org/10.1093/mnras/stv2281},
  doi = {10.1093/mnras/stv2281},
  number = {1},
  journal = {\mnras},
  publisher = {Oxford University Press (OUP)},
  author = {Stone, Nicholas C. and Metzger, Brian D.},
  year = {2016},
  month = {jan},
  pages = {859--883},
}

@article{ELCYWang2026_67,
  title = {{A star’s death by a thousand cuts: the runaway periodic eruptions of AT2023uqm}},
  url = {http://dx.doi.org/10.1016/j.scib.2026.08.025},
  doi = {10.1016/j.scib.2026.08.025},
  journal = {Science Bulletin},
  publisher = {Elsevier BV},
  author = {Wang, Yibo and Wang, Tinggui and Huang, Shifeng and Zhu, Jiazheng and Jiang, Ning and Lu, Wenbin and Shen, Rongfeng and Zhong, Shiyan and Lai, Dong and Yang, Yi and Shu, Xinwen and Xia, Tianyu and Luo, Di and Lyu, Jianwei and Filippenko, Alexei V. and Brink, Thomas G. and Zheng, Weikang and Cai, Minxuan and Xu, Zelin and Wu, Mingxin and Zhang, Xiaer and Wu, Weiyu and Fan, Lulu and Jiang, Ji-an and Kong, Xu and Li, Bin and Li, Feng and Liang, Ming and Luo, Wentao and Tang, Jinlong and Wan, Zhen and Wang, Hairen and Wang, Jian and Xue, Yongquan and Yao, Dazhi and Zhang, Hongfei and Zhao, Wen and Zheng, Xianzhong and Zhu, Qingfeng and Zuo, Yingxi},
  year = {2026},
  month = {Aug},
}

@article{ELCRomLinialKaurSari2024_68,
  title = {{Dynamics Around Supermassive Black Holes: Extreme-mass-ratio Inspirals as Gravitational-wave Sources}},
  volume = {977},
  url = {http://dx.doi.org/10.3847/1538-4357/ad8b1d},
  doi = {10.3847/1538-4357/ad8b1d},
  number = {1},
  journal = {\apj},
  publisher = {American Astronomical Society},
  author = {Rom, Barak and Linial, Itai and Kaur, Karamveer and Sari, Re'em},
  year = {2024},
  month = {Dec},
  pages = {7},
}

@article{ELCLinialSari2023_69,
  title = {{Unstable Mass Transfer from a Main-sequence Star to a Supermassive Black Hole and Quasiperiodic Eruptions}},
  volume = {945},
  url = {http://dx.doi.org/10.3847/1538-4357/acbd3d},
  doi = {10.3847/1538-4357/acbd3d},
  number = {2},
  journal = {\apj},
  publisher = {American Astronomical Society},
  author = {Linial, Itai and Sari, Re'em},
  year = {2023},
  month = {Mar},
  pages = {86},
}

@article{ELCKaurRomSari2025_70,
  title = {{Semianalytical Fokker–Planck Models for Nuclear Star Clusters}},
  volume = {980},
  url = {http://dx.doi.org/10.3847/1538-4357/ada8a8},
  doi = {10.3847/1538-4357/ada8a8},
  number = {1},
  journal = {\apj},
  publisher = {American Astronomical Society},
  author = {Kaur, Karamveer and Rom, Barak and Sari, Re'em},
  year = {2025},
  month = {Feb},
  pages = {150},
}

@book{ELCBinneyTremaine2008_B1,
  title = {{Galactic Dynamics: Second Edition}},
  url = {http://dx.doi.org/10.1515/9781400828722},
  doi = {10.1515/9781400828722},
  publisher = {Princeton University Press},
  author = {Binney, James and Tremaine, Scott},
  year = {2008},
  month = {Dec},
  edition = {2},
}

@book{ELCKippenhahnWeigertWeiss2012_B2,
  title = {{Stellar Structure and Evolution}},
  url = {http://dx.doi.org/10.1007/978-3-642-30304-3},
  doi = {10.1007/978-3-642-30304-3},
  publisher = {Springer Berlin Heidelberg},
  author = {Kippenhahn, Rudolf and Weigert, Alfred and Weiss, Achim},
  year = {2012},
  edition = {2},
}

@book{ELCksendal2003_B3,
  title = {{Stochastic Differential Equations}},
  url = {http://dx.doi.org/10.1007/978-3-642-14394-6},
  doi = {10.1007/978-3-642-14394-6},
  publisher = {Springer Berlin Heidelberg},
  author = {{\O}ksendal, Bernt},
  year = {2003},
  edition = {6},
}

@article{ELCGuillochonRamirezRuiz2015Erratum,
  title = {{ERRATUM: “HYDRODYNAMICAL SIMULATIONS TO DETERMINE THE FEEDING RATE OF BLACK HOLES BY THE TIDAL DISRUPTION OF STARS: THE IMPORTANCE OF THE IMPACT PARAMETER AND STELLAR STRUCTURE” (2013, ApJ, 767, 25)}},
  volume = {798},
  url = {http://dx.doi.org/10.1088/0004-637X/798/1/64},
  doi = {10.1088/0004-637x/798/1/64},
  number = {1},
  journal = {\apj},
  publisher = {American Astronomical Society},
  author = {Guillochon, James and Ramirez-Ruiz, Enrico},
  year = {2015},
  month = {jan},
  pages = {64},
}

@article{ELCBandopadhyaySpin2026,
  title = {{The Role of Stellar Spin in Repeating Partial Tidal Disruption Events}},
  volume = {1007},
  url = {http://dx.doi.org/10.3847/1538-4357/ae8f31},
  doi = {10.3847/1538-4357/ae8f31},
  number = {2},
  journal = {\apj},
  publisher = {American Astronomical Society},
  author = {Bandopadhyay, Ananya and Amend, Benjamin and Coughlin, Eric R. and Nixon, C. J. and Pasham, Dheeraj R. and Wevers, T.},
  year = {2026},
  month = {Aug},
  pages = {181},
}

@article{ELCMardling1995Chaos,
  author = {Mardling, Rosemary A.},
  title = {{The Role of Chaos in the Circularization of Tidal Capture Binaries. I. The Chaos Boundary}},
  journal = {\apj},
  year = {1995},
  volume = {450},
  pages = {722},
  doi = {10.1086/176178},
  url = {https://doi.org/10.1086/176178},
}

@article{ELCKumarGoodman1996,
  author = {Kumar, Pawan and Goodman, Jeremy},
  title = {{Nonlinear Damping of Oscillations in Tidal-Capture Binaries}},
  journal = {\apj},
  year = {1996},
  volume = {466},
  pages = {946},
  doi = {10.1086/177565},
  url = {https://doi.org/10.1086/177565},
}

@article{ELCPodsiadlowski1996,
  author = {Podsiadlowski, P.},
  title = {{The response of tidally heated stars}},
  journal = {\mnras},
  year = {1996},
  volume = {279},
  pages = {1104--1110},
  doi = {10.1093/mnras/279.4.1104},
  url = {https://doi.org/10.1093/mnras/279.4.1104},
}

\end{document}